\documentclass[acmsmall,authorversion]{acmart}

\usepackage{listings}
\usepackage{booktabs}
\usepackage{url}
\usepackage{graphicx}
\usepackage{array}
\usepackage{soul}
\usepackage{color}
\usepackage{xspace}
\usepackage{multirow}
\usepackage{parcolumns}
\usepackage{tikz}
\usetikzlibrary{mindmap}
\usepackage{adjustbox}

\usetikzlibrary{tikzmark}

\usepackage[utf8]{inputenc}
\usepackage[T1]{fontenc}
\usepackage[edges]{forest}
\usetikzlibrary{fit}

\definecolor{gitredcolor}{rgb}{56,139,253}

\newcommand{\mytikzmark}[1]{%
  \tikz[overlay,remember picture,baseline] \coordinate (#1) at (0,0) {};}

\newcommand{\redhighlight}[2]{%
  \draw[red,line width=12pt,opacity=0.3]%
    ([yshift=4pt]#1) -- ([yshift=4pt]#2);%
}

\newcommand{\highlight}[2]{%
  \draw[green,line width=12pt,opacity=0.3]%
    ([yshift=4pt]#1) -- ([yshift=4pt]#2);%
}

\definecolor{dkgreen}{rgb}{0,0.6,0}
\definecolor{gray}{rgb}{0.5,0.5,0.5}
\definecolor{mauve}{rgb}{0.58,0,0.82}
\definecolor{darkblue}{rgb}{0.0,0.0,0.6}
\definecolor{cyan}{rgb}{0.0,0.6,0.6}

\makeatletter
\newcommand{\linebreakand}{%
  \end{@IEEEauthorhalign}
  \hfill\mbox{}\par
  \mbox{}\hfill\begin{@IEEEauthorhalign}
}
\makeatother

\newcounter{observation}

\newcolumntype{L}[1]{>{\raggedright\let\newline\\\arraybackslash\hspace{0pt}}m{#1}}
\newcolumntype{C}[1]{>{\centering\let\newline\\\arraybackslash\hspace{0pt}}m{#1}}
\newcolumntype{R}[1]{>{\raggedleft\let\newline\\\arraybackslash\hspace{0pt}}m{#1}}

\newcommand{\ardupilot}{ArduPilot}
\newcommand{\paparazzi}{Paparazzi UAV}
\newcommand{\librepilot}{LibrePilot}

\newcommand{\control}{\rmfamily\itshape control \normalfont}
\newcommand{\noncontrol}{\rmfamily\itshape non-control \normalfont}

\newcommand{\RQone}{How well can we automatically identify the control related commits within projects using machine learning approaches?}
\newcommand{\RQtwo}{Which factors are useful in determining the control commits?}
\newcommand{\RQthree}{Is cross-project training beneficial in predicting control commits?}

\setcopyright{acmlicensed}
\copyrightyear{2024}
\acmYear{2024}
\acmJournal{TCPS}
\acmVolume{8}
\acmNumber{4}
\acmArticle{39}
\acmMonth{11}
\acmDOI{10.1145/3678259}

\begin{document}

\title{Carving out Control Code: Automated Identification of Control Software in Autopilot Systems}

\author{Balaji Balasubramaniam}
\email{balu@k-state.edu}
\affiliation{%
  \institution{Department of Integrated Studies, Kansas State University}
  \streetaddress{2310 Centennial Rd}
  \city{Salina}
  \state{Kansas}
  \country{USA}
  \postcode{67401}
}

\author{Iftekhar Ahmed}
\email{iftekha@uci.edu}
\affiliation{%
  \institution{Department of Informatics, University of California, Irvine}
  \streetaddress{Campus Dr}
  \city{Irvine}
  \state{California}
  \country{USA}
  \postcode{92697}
}

\author{Hamid Bagheri}
\email{hbagheri@unl.edu}
\affiliation{%
  \institution{School of Computing, University of Nebraska–Lincoln}
  \streetaddress{1400 R Street}
  \city{Lincoln}
  \state{Nebraska}
  \country{USA}
  \postcode{68588-0419}
}

\author{Justin Bradley}
\email{jmbradley@ncsu.edu}
\affiliation{%
  \institution{Department of Computer Science, North Carolina State University}
  \streetaddress{890 Oval Dr}
  \city{Raleigh}
  \state{North Carolina}
  \country{USA}
  \postcode{27695}
}

\begin{abstract}

Cyber-physical systems interact with the world through software controlling physical effectors. Carefully designed controllers, implemented as safety-critical control software, also interact with other parts of the software suite, and may be difficult to separate, verify, or maintain. Moreover, some software changes, not intended to impact control system performance, \emph{do} change controller response through a variety of means including interaction with external libraries or unmodeled changes only existing in the cyber system (e.g., exception handling). As a result, identifying safety-critical control software, its boundaries with other embedded software in the system, and the way in which control software evolves could help developers isolate, test, and verify control implementation, and improve control software development. In this work we present an automated technique, based on a novel application of machine learning, to detect commits related to control software, its changes, and how the control software evolves. We leverage messages from developers (e.g., commit comments), and code changes themselves to understand how control software is refined, extended, and adapted over time. We examine three distinct, popular, real-world, safety-critical autopilots -- \ardupilot, \paparazzi, and \librepilot \ to test our method demonstrating an effective detection rate of 0.95 for control-related code changes.

\end{abstract}



\received{11 October 2023}
\received[revised]{5 May 2024}
\received[accepted]{25 June 2024}

\maketitle

\section{Introduction}

Cyber-Physical Systems interact with the world through complex software and physical hardware. Controllers, implemented as software, provide the primary means of enabling this interaction. Models provide guarantees about performance of the controllers, while an associated faithful implementation hopes to assure those properties. The implemented control software may only be a small portion of a potentially large software suite consisting of many components, and yet, the boundaries of the control software, and its interactions with the rest of the software suite are not always clear or well understood and may abrogate the carefully crafted guarantees. Indeed, in previous work we demonstrated that safety-critical control software may change frequently and significantly, and that these changes may impact controller performance even when the changes cannot be represented in the controller design~{\cite{Balasubramaniam2020iccps}}.

\begin{figure*}
    \centering
    \includegraphics[width=0.8\textwidth]{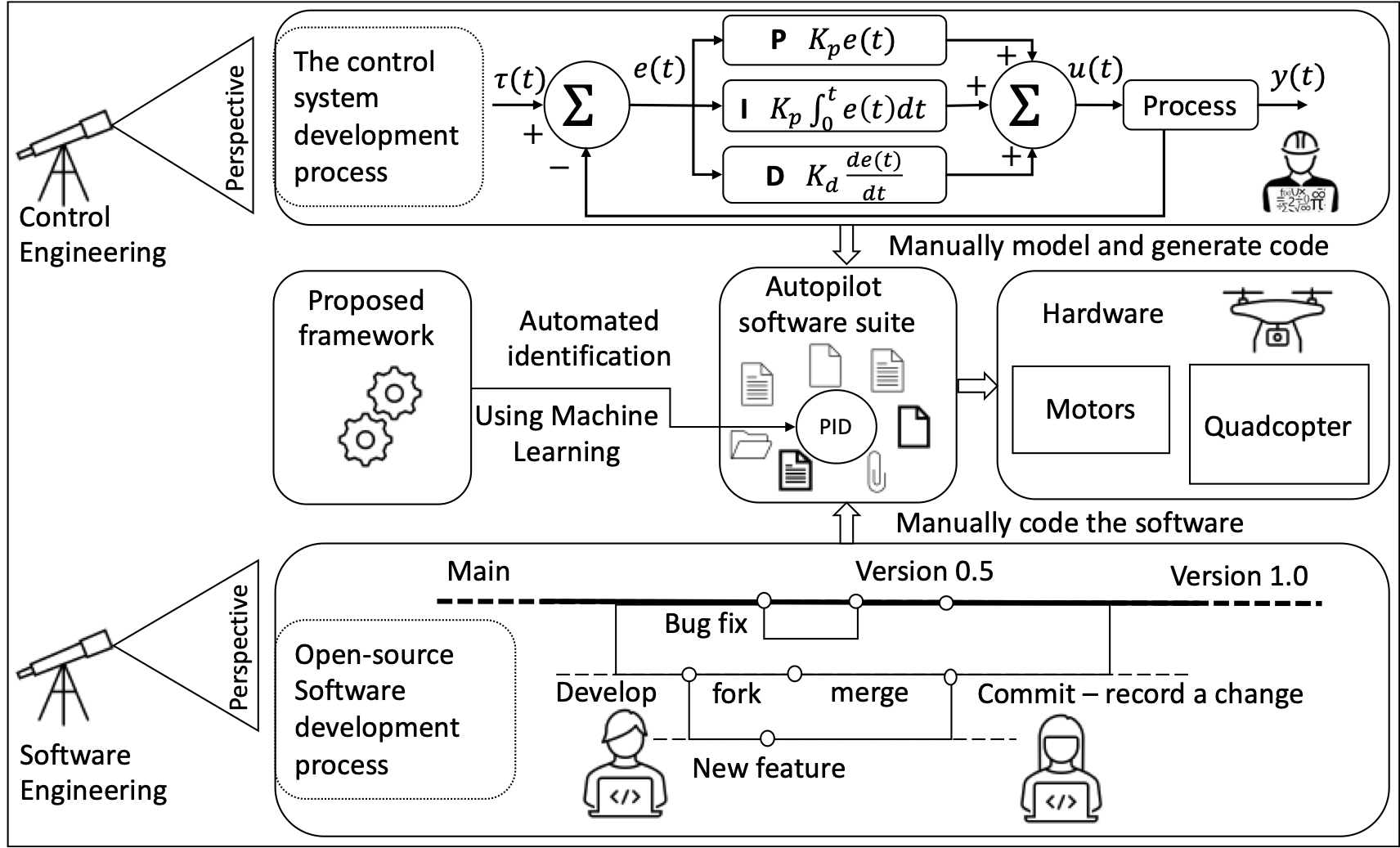}
    \caption{Larger vision to bridge control engineering and software engineering.}
    \Description{This figure shows the larger vision of our proposed framework to bridge control engineering and software engineering.}
    \label{fig:MotivationFigure}
\end{figure*}

This is especially true in small Uncrewed Robotic Systems, most commonly deployed using open source control and autonomy software\footnote{The ArduPilot website reports that over one million vehicles use this code base, including companies like 3DR, PrecisionHawk, AgEagle, Insitu Boeing, Kespry, branches of the US military, and NASA among others.}. ArduPilot, Paparazzi UAV, LibrePilot, PX4 and others are amongst those which were developed from the ground up in software, as opposed to a more traditional model$\rightarrow$implementation design flow. This means models may not exist for these controllers and performance guarantees are missing, exacerbating the problem. It also means developers may not understand the significance of changes they make to the control software since the boundaries around the ``control law'' may be unclear. In this work we have developed an algorithm to automatically isolate changes to a larger autonomy software suite that may impact control performance, or the controller itself. The algorithm is tested on three large, popular, open-source safety-critical autopilot suites: \ardupilot, \librepilot, and \paparazzi. This capability can help developers understand the boundaries of the control software and identify what needs tested, verified, and validated in the  software and improve its associated development. Ultimately, as shown in Figure \ref{fig:MotivationFigure}, we imagine this tool as a part of a larger software suite that automatically identifies changes to the control software, categorizes them, and then obtains a total controller robustness score of the newly changed control software.

\subsection{Research Questions}
Designs, software, and hardware components for successful CPS evolve over their lifetime to fix bugs, repair damage, or provide new features. In our previous work \cite{Balasubramaniam2020iccps}, we showed how quickly CPS and control software can evolve, and that many changes may not be captured in design models (e.g., exception handling), and hence not amenable to model-based design with automatic code generation \cite{Balasubramaniam2020iccps}. But the core of the process was manual identification and categorization of the control software and associated changes. Here we advance that work by developing an automated framework to 1) identify control related commits\footnote{In version control systems, such as Git, SVN, a commit is an operation which sends the latest software code changes of the original source code to the software repository, each such change is logged by commit IDs that are identified by unique hash values. This commit ID is created whenever a new commit is recorded and provides traceability benefits. Hence, we use this commit as our fundamental unit for our categorization.}, and 2) identify maintenance changes/commits that do not impact the control software. For this purpose we define two types of commits/changes:
\begin{itemize}
    \item Non-control commits: changes that have no impact on the controller. These changes are either for another part of the system software, or are software maintenance changes such as documentation, refactoring, or abstraction.
    \item Control commits: changes that impact control software and performance.
\end{itemize}

With these definitions in mind, we address the following research questions:

\noindent\textbf{RQ1:} \RQone

\noindent\textbf{RQ2:} \RQtwo

\noindent\textbf{RQ3:} \RQthree

We present an automated machine learning-based framework to identify changes and commits to the safety-critical control software with 0.95 accuracy in \ardupilot, \paparazzi, and \librepilot.
This framework, in addition to answering the research questions above, addresses the key foundational opportunity to identify, extract, examine, and measure the changes made to the control software, paving the way for meeting the challenges mentioned. This framework gives us the ability to rapidly study control software evolution, helping us identify principles and rules for the creation of future tools that incorporate this evolution for controller development and maintenance. Because we can identify the boundaries of control software and associated changes, we can develop software engineering and control design strategies to produce more robust controllers to software changes.

\begin{figure*}
    \centering
    \includegraphics[width=0.8\textwidth]{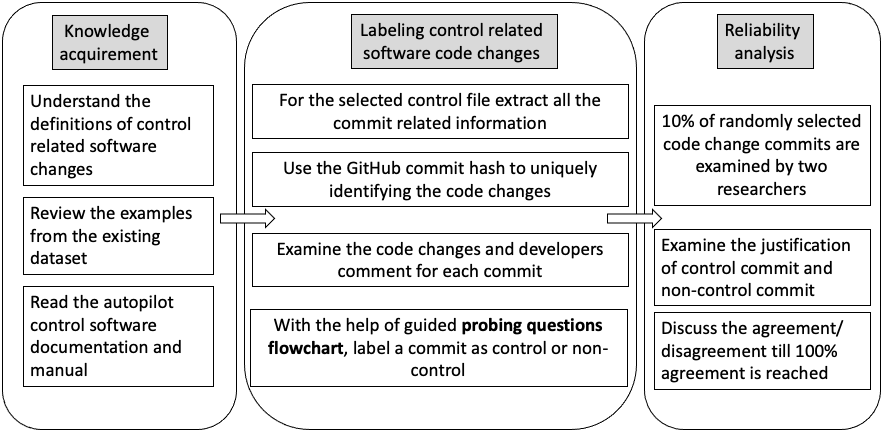}
    \caption{Manual labelling Process}
    \Description{This figure shows the manual labeling process in three phases: knowledge acquirement, labeling control code changes, and reliability analysis.}
    \label{fig:Manual labelling Process}
\end{figure*}

Figure \ref{fig:Manual labelling Process} and Figure \ref{fig:AutomationProcess} depict a high-level overview of our automation framework to address the first and third research questions, which consists of analysis steps and employing machine learning algorithms for classification. The process to answer RQ2 starts by systematically analyzing the code changes that are responsible to identify control related commits and then organize them in a mindmap.

The remainder of the paper is organized as follows. In Section~\ref{sec:background} we mention existing work in mining code changes and empirical studies of coding practices and automation. Section~\ref{sec:method} describes the tool that we developed and the methodology of our empirical study. In sections~\ref{sec:discussion} we talk about the results of our study and their implications, in Section~\ref{sec:threats} we list possible threats to validity of our research, and in Section~\ref{sec:conclusions} we draw up conclusions and discuss possible directions for future work.

\section{Methodology}
\label{sec:method}
Our goal is to automate the identification of control code changes. We collect a representative corpus of code changes from the autopilot controller software projects mentioned. These code changes are examined by five different machine learning classifiers. We use the following process during our study: (A) we collect a sample of control files from the autopilot controller software projects; (B) we extract all the code changes from these control files; (C) we label each and every code change as either control or non-control related change; (D) we conduct supervised training with five different machine learning classifiers and compare the results; (E) we repeat the above steps for cross-project control prediction. We describe each of these steps in further detail in the following subsections.

\subsection{Project Selection}

The prime aim of the project selection was to: (1) analyse autopilot system that is representative of code developed in the real world, (2) include significant safety-critical control code changes with many available versions reflecting their software development process, and (3) support reproducibility of the results obtained from our methodology. Therefore, we only select active, open-source autopilot software projects from GitHub. In addition, we opted to select projects that use programming languages C/ C++ for two reasons: first, embedded systems widely use C or C++, and second, ``compiled'' languages are extremely efficient as they are fast and stable making them often more suitable for low-level control.

We began by selecting two autopilot software projects - \ardupilot \ \cite{\ardupilot } and \paparazzi \ \cite{PaparazziUAV}. PX4 \cite{PX4}, another very popular open-source autopilot, was, in part, derived from \ardupilot, having collaborated to produce the full flight control stack\footnote{The history of PX4 website URL - https://auterion.com/company/the-history-of-pixhawk/}. As a result, we have not selected it in this work, believing it might not add meaningfully to our results since PX4 and ArduPilot may share common design, file, and style elements. Additionally, ArduPilot is more mature, having been in development for longer (circa 2009); PX4 did not exist till 2012. We analyzed \ardupilot \ and \paparazzi \ projects that have more than ten years of development history and can operate a variety of vehicles including airplanes, multi-rotors, helicopters, and boats. These repositories have 448 and 99 contributors respectively. Also, they contain $\sim$38,000 and $\sim$15,400 code changes respectively. The latest version contains approximately 441k Lines Of Code (LOC) and 1.3M LOC, respectively.

Our previous research \cite{Balasubramaniam2020iccps} demonstrated that small code changes can dramatically affect a controller’s behavior using a mutation tool. It uses abstract syntax tree (AST) parsing to change the software code locations, such as the control variables. We quantified the control performance algorithm via eight traditional control step response metrics: rise time, settling time, settling min, settling max, overshoot, undershoot, peak, and peak time. And found that small code changes can dramatically affect a controller’s behavior. In the current work, our novel framework addresses the key foundational opportunity to identify, extract, examine, and measure the changes made to the control software, paving the way for meeting future challenges. To facilitate the rapid study of control software, we built a machine-learning tool. Automating this classification process will help facilitate a more rapid study of control software.

To test the cross-project evaluation of our proposed automatic classification, we selected a third project -- also widely used autopilot software -- \librepilot \ \cite{LibrePilot}. It provides a sophisticated control system that supports various flight modes and can operate on a variety of vehicles including multi-rotors, fixed wing, and cars. It has over 11 years of well maintained history, and its code base is accessible through a git repository that stores the code changes committed by the developers since June, 2010. As of October 2021, the repository includes 66 contributors that have committed almost 15,000 changes. The latest version of \librepilot \ contains approximately 452k lines of code (LOC) in C/C++. The details of the three autopilot software projects are presented in Table \ref{tab:statistics of all the dataset}.

Although ``control'' can be more broadly defined when considering a full autonomy stack that includes successive loop closure, guidance, navigation, and planning, we focus on, and limit our analysis to the control files that provide coverage of functionality associated with position and attitude control. We selected a total of 15 control files central to position and attitude control from the three different autopilot software projects. We then analyzed a total of 1,435 commits, 471 commits from \librepilot \ and 964 commits from \ardupilot \ and \paparazzi, where each commit included changes to at least one of the target files.

\begin{table*}
    \centering
    \begin{tabular}{c >{\centering}m{15mm} >{\centering}m{20mm} m{10mm} >{\arraybackslash}m{40mm}}
        \hline
        \textbf{Repository name} & \textbf{Total commits} & \textbf{Development duration} & \textbf{LOC} & \textbf{Code profile\cite{GitHubCompare}}\\
        \hline
        ArduPilot & 63,066 & ~13 years & 441k & C++: 63\% Python: 12\% C: 10\% Objective-C: 9\% Lua: 3\% HTML: 1\% MATLAB: 1\%  \\
        Paparazzi UAV & 16,339 & ~10 years & 1.3m & C: 76\% OCaml: 7\% Python: 7\% Perl: 3\% Makefile: 2\% C++: 2\% Scilab: 1\% MATLAB: 1\% Processing: 1\%\\
        LibrePilot & 15,662 & ~11 years & 452k & C: 59\% C++: 34\% Fortran: 3\% Assembly: 1\% HTML: 1\% Python: 1\% Makefile: 1\% \\
         \hline
    \end{tabular}
    \caption{Details of three autopilot software projects}
    \label{tab:statistics of all the dataset}
\end{table*}

\subsection{Manual Labeling}

Identifying the code changes that impact the control is not a trivial task as all code changes either directly or indirectly impact the control of the vehicle. Adding to the complexity of identifying control related code changes, a commit can change more than one line of code in more than one file. In software engineering, we capture the change occurring in a file using a measure called code churn \cite{hall2000software}. To further highlight the implication, we use the “Rewrite Rate” metric to capture how often the original controller software has essentially rewritten. It is computed as \(\frac{Z}{Y}\), where Z is the code churn and Y is lines of code changed in the earliest commit. From our previous work \cite{Balasubramaniam2020iccps}, we observed that half of the analyzed files represent ``Rewrite Rates'' of around or above 20, indicating those control files have almost nothing in common with the original versions. To give perspective, even the file with the lowest growth rate, AC\_PosControl.cpp, has been rewritten almost three times.

To manually label a code change as a \control\footnote{We use a different font, sans-serif typeface italic shape, to distinguish the use of the word control as a label name.} category we followed the process in Figure \ref{fig:Manual labelling Process}. The labeling process is performed in three phases: (1) knowledge acquirement, (2) labeling control related code change, and (3) reliability analysis. In the knowledge acquirement phase, we gathered the relevant knowledge required to identify control related software change. The first step in this phase is to understand the definitions of control category code change. To further enhance the knowledge we also looked at the definitions and examples from our previous work \cite{Balasubramaniam2020iccps} for better understanding. As an additional resource, online documentation about the control code was used.

\begin{figure}[h!]
    \centering
    \includegraphics[width=0.65\textwidth]{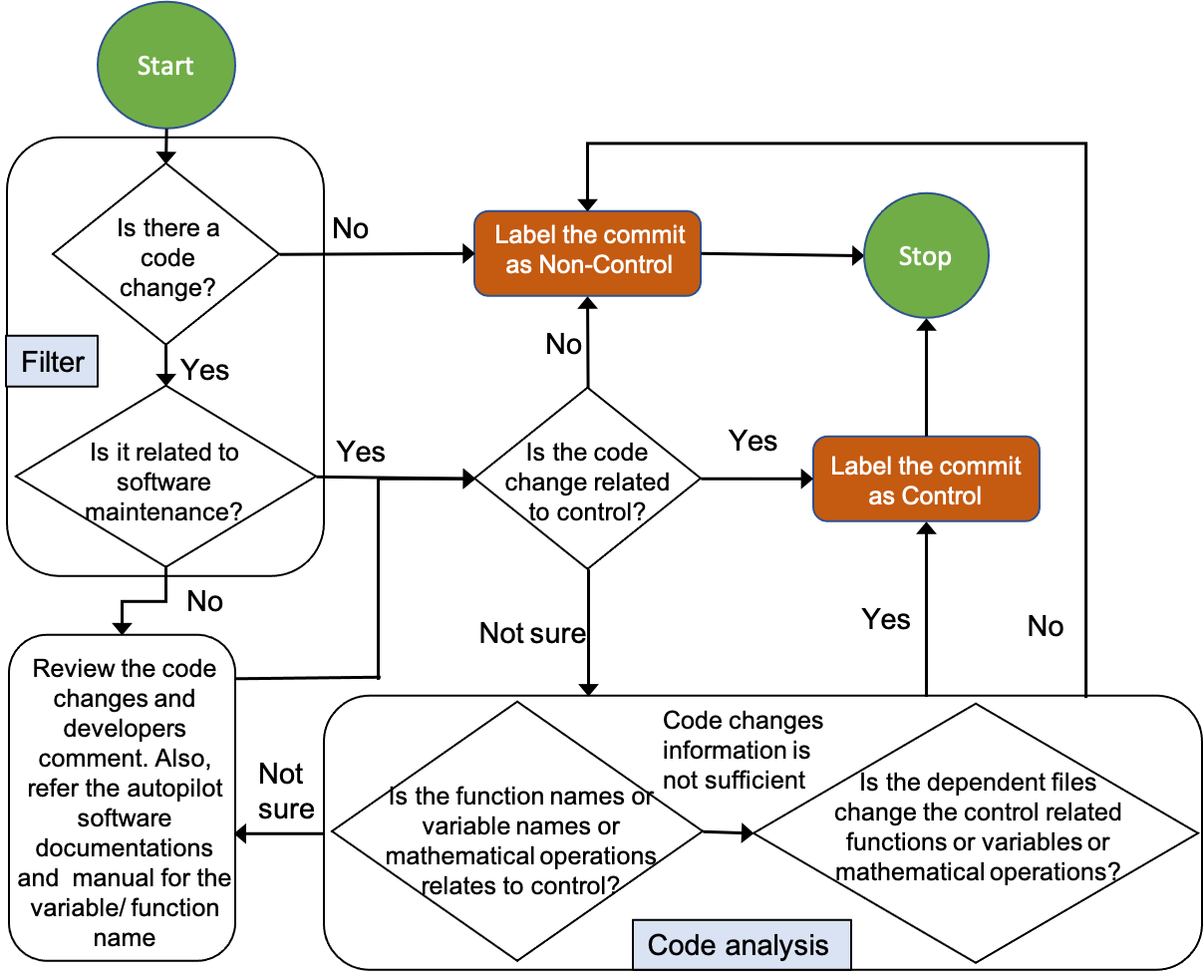}
    \caption{Probing Questions Approach}
    \Description{This figure shows the probing questions approach that walks through the code analysis process for labeling the control code changes as either control or non-control.}
    \label{fig:ProbingQuestionsApproach}
\end{figure}

The second phase involves examining the code change commits. We used the following materials for our guidance – autopilot software manual and documentation, developer comments, and aerospace drone\-/\-control keywords. With this information, each commit will be analyzed as shown in Figure \ref{fig:ProbingQuestionsApproach}, based on the probing questions \cite{anish2016probing} labeling flowchart. We identified all changes and tried to determine whether or not a change impacts the control code in some way. If it impacts the control code then we label it as ``control.'' Otherwise, we label as ``non-control.'' This may not always be a straightforward process as some changes may indirectly impact control code. To mitigate this we manually analyzed the code changes to see the impact on control code. Finally, if the code change impacts the control of the vehicle we label that commit as \control and anything else was put into the \noncontrol\footnote{Similar to control label, we use a different font, sans-serif typeface italic shape, to distinguish the use of the word non-control as a label name.} category. This process is repeated for all the commits. The total number of \control and \noncontrol commit instances in the three autopilot software projects are presented in Table \ref{tab:control and non-control instances in the dataset}.

Finally, to understand the agreement between the different researchers we use 10\% of the commits to validate our findings between the authors. From the pool of 471 commits, we extracted and labeled a random sampling of 47 commits (approximately 10\% of all commits). This random sample represents the code changes in three different autopilot software projects. We had 93\% agreement and 100\% agreement in the control-labeled commits and non-control-labeled commits respectively.

\begin{equation}
\kappa = \frac{Pr(O) - Pr(C)}{1 - Pr(C)}
\label{CohenKappa}
\end{equation}

calculates the degree of agreement between authors during the manual labeling process. We use the inter-rater reliability metric using Cohen's, $\kappa$. In this equation, $Pr(O)$ represents the actual observed agreement, and $Pr(C)$ represents the chance agreement. As Cohen's kappa $\kappa$ takes into account the rater agreement due to chance. We adopted the chance agreement calculation from Mary L. McHugh  \cite{mchugh2012interrater}. Our manual analysis of Cohen's kappa is 0.84, which can be interpreted as almost perfect agreement. After the first and second iteration, we had 98\% agreement and 100\% agreement in the control labeling respectively.

The difficulty in the manual labeling process is to hastily base the classification on a single metric or one aspect of the commit rather than understanding the entirety of the code change and its impact on the control of the vehicle. For example, as shown in Listing 1, we highlight a deceptively simple code change, the renaming of \texttt{Airspeed} to \texttt{TrueAirspeed}\footnote{``True airspeed'' is the idealized airspeed of an aircraft used for planning purposes.} in the \texttt{pathplanner.c} file. However, in reality, this single commit changed a total of 11 files with 55 code additions and 38 code deletions. Based on the developer's comment and code change, one may be tempted to label this code change as \noncontrol as it is a simple rename. However, upon further inspection, based on the probing questions approach, in the same commit, we find that there is another file called \texttt{baroairspeed.xml} in which the data for this variable is actually changed. In this case, the \texttt{baroairspeed.xml} file already had both the \texttt{Airspeed} parameter and \texttt{TrueAirspeed} parameter. After the code change, the developers renamed \texttt{Airspeed} to \texttt{CalibratedAirspeed}\footnote{``Calibrated airspeed'' is indicated, or measured airspeed corrected for instrument and positional errors.} in \texttt{baroairspeed.xml} file. But in the \texttt{pathplanner.c} file calculation, however, they renamed \texttt{Airspeed} to \texttt{TrueAirspeed}. Hence, the velocity calculation end result is impacted because the data is potentially significantly different.

\vspace{0.2cm}
\begin{center}
\begin{adjustbox}{width=10cm}
\begin{lstlisting}[escapechar=@,caption={Code changes in papthplanner.c file},captionpos=b]
 BaroAirspeedData baroAirspeed;
 BaroAirspeedGet (&baroAirspeed);
 if (baroAirspeed.BaroConnected == BAROAIRSPEED_BAROCONECTED_TRUE) {
     @\mytikzmark{rhl1Start}@-		velocity = baroAirspeed.Airspeed;@\mytikzmark{rhl1End}@
     @\mytikzmark{hl2Start}@+		velocity = baroAirspeed.TrueAirspeed;@\mytikzmark{hl2End}@
 }
\end{lstlisting}

\begin{tikzpicture}[remember picture, overlay]
        \redhighlight{rhl1Start}{rhl1End}
        \highlight{hl2Start}{hl2End}

\end{tikzpicture}

\end{adjustbox}
\end{center}

\vspace{0.2cm}

\begin{table}[!htb]
\renewcommand{\arraystretch}{0.8}
    \begin{center}
        \begin{tabular}{@{}l l l l l@{}}
        \toprule
        & \textbf{ArduPilot} & \textbf{Paparazzi UAV} & \textbf{LibrePilot} & \textbf{Total} \\
        \midrule
        Non-Control & 189       & 225       & 180 & 594 \\
        \midrule
        Control & 396     & 154    & 291  & 841 \\
        \midrule
        Total   & 585     & 379  & 471 & 1435 \\
        \bottomrule
        \end{tabular}
        \caption{Number of control and non-control commit instances in the three different autopilot software projects as of October 22, 2022.
        }
        \label{tab:control and non-control instances in the dataset}
    \end{center}
\end{table}

\subsection{Machine Learning}

Our objective is to perform extensive analysis on a large scale, requiring an automated method. Through manual analysis, we found that basic keyword or rule-based techniques struggled to accurately identify control-related code changes. Traditional software engineering techniques take the rules-based approach to solving problems. Machine learning techniques, on the other hand, learn from data and solve problems. Recognizing the limitations of such approaches, we opted to implement a machine learning-based method, which offers more sophisticated and accurate identification capabilities.

\begin{figure}[H]
    \centering
    \includegraphics[width=0.65\textwidth]{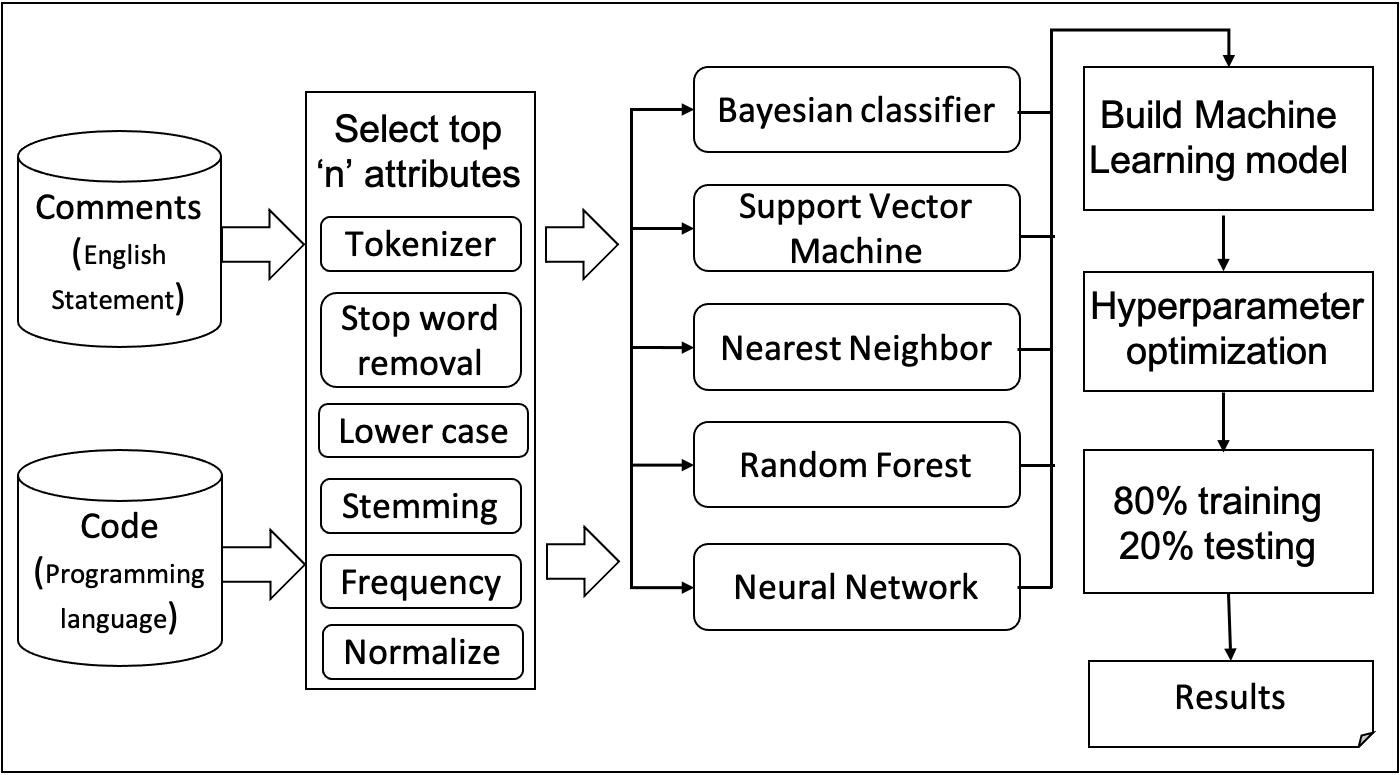}
    \caption{Automated machine learning-based framework to identify the safety-critical control software changes}
    \Description{This figure shows the automated machine learning-based framework to identify the safety-critical control software changes.}
    \label{fig:AutomationProcess}
\end{figure}

To automate the identification of control code changes, as shown in Figure \ref{fig:AutomationProcess}, we used 5 machine learning techniques: Bayesian classifier \cite{BayesNet_van2008handbook}, Support Vector Machine \cite{SVM_Platt1999FastTO}, Nearest Neighbor \cite{NearestNeighbor_aha1991instance}, Random Forest \cite{RandomForest_breiman2001random}, and Neural Network \cite{MLP_morariu2018weka}. We used a wide range of learning techniques to reduce the risk of dependence on a particular algorithm or implementation. We observed that the selection of top ‘n’ feature attributes included common control keywords (e.g., control, derivative, error, feedforward, filter, frame, frequency, gain, integral, kalman, proportional) and also keywords specific to the target autopilot controller (e.g., acceleration, altitude, distance, pitch, roll, yaw, waypoint, speed, velocity). We used the Auto-WEKA \cite{kotthoff2019auto} with 10-fold cross-validation for evaluation.

This binary classification approach for discerning control-related code changes offers both novelty and practical utility. Traditionally, identifying such changes demanded intricate, time-consuming methods like manual scrutiny or complex rule-based systems. However, with a straightforward binary classification model, this process becomes streamlined and automated, yielding significant time and resource savings. This model expedites accurately detecting control-related changes, enhancing software maintenance, debugging, and enhancement endeavors. Moreover, its simplicity facilitates seamless integration into existing development workflows, empowering software engineers and developers to manage and monitor control code alterations effectively. Notably, the model's feature selection enables users to understand the classification rationale, enhancing its real-world applicability.

\subsubsection{BayesNet} We use the Bayesian Network classifier \cite{BayesNet_van2008handbook} that applies Bayes rule, both qualitatively and quantitatively, to classify our code change commits either into \control or \noncontrol. Intuitively, the qualitative component of a Bayesian network explicates features in the code change commits and captures the direct influences between them. The quantitative component in the form of conditional probabilities quantify the dependencies between features from code change commits. We also used the Grid search technique to perform hyperparameter optimization for different classifier configurations. Hyperparameter optimization directly controls the behaviors of training algorithms and significantly affects the performance of machine learning models \cite{wu2019hyperparameter}. We varied two parameters: (1) alpha is used for estimating the probability tables and can be interpreted as the initial count on each value, and (2) the maximum number of parents in the Bayes net.

\subsubsection{Support Vector Machine (SVM)} Based upon an assumption that code changes would be linearly separated across factors, we selected SVM \cite{SVM_Platt1999FastTO}. Our SVM uses the standard Radial Bases Function (RBF) Kernel \cite{kuo2013kernel} and for the other parameters we performed a grid search to choose the best classification. This configuration result had a gamma (\$gamma ) ranging from 0.1 to 0.0001, a complexity C ranging from 1 through 100 and one maximum iterator.

\subsubsection{Random Forest:} Since Random forests do not overfit because of the Law of Large Numbers, they are an effective tool in prediction \cite{RandomForest_breiman2001random}. Injecting the right kind of randomness makes them accurate classifiers. We configured the maximum depth of the tree from 0 to 10 and also the number of features that sets the number of randomly chosen attributes. We configured a batch size of 100 that determines the size of the instances used for training a classifier.

\subsubsection{Nearest Neighbor:} We used instance-based nearest neighbor classifier, which uses similarity of the closely related instances to make predictions \cite{NearestNeighbor_aha1991instance}. We selected this classifier technique as it makes no assumptions. It uses knowledge of the nearest data points to predict the output and hence used as a first option when there is a little or no prior knowledge. We configured the number of neighbors from 0 to 100 and the window size to get the maximum number of instances allowed in the training.

\subsubsection{Multi-Layer Perceptron:} We used a Multi-Layer Perceptron to see if it could leverage hidden relationships not explored in the other algorithms \cite{MLP_morariu2018weka}. We configured our Perceptron with a 0.3 learning rate, a 0.2 momentum, and 500 epochs. The Perceptron would terminate its validation testing after not being able to reduce its error 20 times in a row.

We also used Auto-WEKA \cite{kotthoff2019auto} for identifying the best classifier, which automatically searches through the joint space of WEKA’s learning algorithms and their respective hyperparameter settings to maximize performance, using sequential model-based optimization \cite{brochu2010tutorial} (a Bayesian optimization method). In Table \ref{tab:Hyperparameter optimization in machine learning}, we provide hyperparameter details. Though there is one Python based implementation called Auto-sklearn \cite{feurer2019auto}, we chose Auto-WEKA because it comprises a larger space of models and hyperparameters \cite{kotthoff2019auto} compared to Auto-sklearn. As a result, RandomForest and SVM were determined to be the best techniques. These results were generated by running Auto-WEKA with random seed 123 for 5 hours.

\subsubsection{Training and testing}
We applied five different machine learning techniques and Auto-WEKA using 10-fold cross validation and report the results in Table \ref{tab:resultsofmachinelearningprediction}. A total of 1,435 commits, 471 commits from \librepilot \ and 964 commits from \ardupilot \ and \paparazzi \ was used in training and testing. Since 1,435 commits are extracted from three different autopilot software projects, the Table \ref{tab:resultsofmachinelearningprediction} results also shows the cross-project prediction. This is important for some projects, specially projects that do not have historical data to perform any significant training. Hence, we investigated whether it is feasible to perform cross-project training following the method used by Rahman \emph{et al.} \cite{rahman2013and}.

\newcolumntype{L}{>{\centering\arraybackslash}m{4.20cm}}

\begin{table}[]
\begin{tabular}{L L L }
\hline
\textbf{Classifier name} & \textbf{Parameter interval} & \textbf{Parameter description}  \\ \hline
Bayesian Network (BayesNet)    & alpha = [\textbf{0.5},1,1.5,2]       & alpha is used for estimating the probability tables and can be interpreted as the initial count on each value.\\ \cline{2-3}
                 & MaxNrOfParents = [\textbf{1},2,3,4,5]      & MaxNrOfParents sets the maximum number of parents a node in the Bayes net can have.\\ \hline
Support Vector Machine (SMO\_RBFkernel)   & Complexity=[\textbf{1},10,100]     & Complexity parameter.\\ \cline{2-3}
                  & Gamma=[0.1,\textbf{0.01},0.001,0.0001]   & The gamma value. \\ \hline
Random Forest Decision tree (J48)     & Confidence factor=[0.15,\textbf{0.25},0.35,0.45]  & The confidence factor used for pruning (smaller values incur more pruning). \\ \cline{2-3}
                  & minNumObj=[1,\textbf{2},3,4,5]    & Minimum number of instances per leaf.\\ \hline
Nearest neighbor (IBK)  & KNN=[\textbf{1},2,3,4,5]   & Number of neighbors to use.\\ \cline{2-3}
                  & maxInstLeaf=[20,30,\textbf{40},50,60] & The maximum number of instances in a leaf.\\ \hline
                  Multi-Layer Perceptron (NN)   & H=[1,10,100]  & Number of hidden layers. Default:251. \\ \cline{2-3}
                  & learningRate = [0.1,0.2,\textbf{0.3},0.4,0.5] & The learning rate for weight updates.\\ \cline{2-3}
                  & Exponent = [\textbf{1},2,3] & Exponent controls the degree of the polynomial. Set to 1 for the linear kernel. Set to 2 for the quadratic kernel and 3 for the cubic kernel.\\
                  \hline
                  Auto-WEKA (5 hours)     & automatically performs hyperparameter optimization    &
                  \\ \hline
\end{tabular}
\caption{Grid search technique used to perform hyperparameter optimization for different classifiers configuration. (Parameters in bold are the default. Parameter description adapted from Weka documentation.)}
\label{tab:Hyperparameter optimization in machine learning}
\end{table}

\subsection{Measures}
We report the standard precision, recall, False positive rate, and Area Under the receiver operating characteristic Curve (AUC) to asses the performance of the prediction models, because it is independent of prior probabilities \cite{bernstein2007improving}. Also, AUC is a better measure of classifier performance than accuracy because it is not biased by the size of test data. Moreover, AUC provides a ``broader'' view of the performance of the classifier since both sensitivity and specificity for all threshold levels are incorporated in calculating AUC. Other work related to prediction have used AUC for comparison purposes \cite{di2017developer,giger2012method,giger2011comparing,zhang2014towards}. We list the formula used for calculating precision, recall and False positive rate below. Based on the machine learning techniques, we get varying rates of false positives/negatives ($f_{p}$/$f_{n}$), and correct predictions in terms of true positives/negatives ($t_{p}$/$t_{n}$). The AUC curve is created by plotting the recall against the false positive rate (FPR) at various threshold settings.

\vspace{0.5cm}
\noindent\textbf{Precision (P):} A measure of whether the \control predictions were relevant
\begin{equation} \label{precision}
precision = \frac{t_{p}}{t_{p} + f_{p}}.
\end{equation}

\noindent\textbf{Recall (R):} A measure of the percentage of \control instances that were correctly retrieved by prediction models
\begin{equation} \label{recall}
recall = \frac{t_{p}}{t_{p} + f_{n}}.
\end{equation}

\noindent\textbf{False positive rate (FPR):} A measure of the ratio of the number of \control commits wrongly categorized and the total number of actual \control commits.
\begin{equation} \label{FPR}
FPR = \frac{f_{p}}{f_{p} + t_{n}}.
\end{equation}

\section{Evaluation and Results}
\label{sec:discussion}
In this section we discuss the results of our study by placing them in the context of three research questions, which investigate the ability to predict the control commits (RQ1), factors that are useful in determining the control commits (RQ2), and whether we can perform cross-project control commit prediction (RQ3).

\subsection{Results for RQ1: \RQone}

To answer our first research question as to whether we can automatically identify control code, we used the 964 commits from \ardupilot \ and \paparazzi \ and the newly added 471 commits from \librepilot. We applied five different machine learning techniques using 10-fold cross validation: Bayes Network (BayesNet), Support Vector Machine (SVM), Random Forest (RF), Nearest Neighbor (NN), and Multi-Layer Perceptron (MLP). We also used Auto-WEKA, which automatically searches through the joint space of WEKA's learning algorithms and their respective hyperparameter settings to maximize performance and identify the best classifier. The algorithm with the best performance according to Table \ref{tab:resultsofmachinelearningprediction} is Random Forest, which has the highest AUC of 0.95. Table \ref{tab:resultsofmachinelearningprediction} shows the results in terms of precision, recall, and AUC.

\begin{table}[H]
\small
\aboverulesep=0ex
\belowrulesep=0ex

\caption{Results of automatic identification of Control code changes in ArduPilot, LibrePilot and Paprazzi UAV}

\begin{tabular}{@{}c c c c c@{}}
 \toprule
 \multirow{4}{4em}{Comment (English sentence)} & \textbf{Class} & \textbf{Precision} & \textbf{Recall} & \textbf{AUC}  \\
 \cline{2-5}
 & Non-Control & 0.86 & 0.65  & 0.87  \\
 &  Control & 0.79 & 0.93  & 0.87  \\
 &  Weighted Avg. & 0.82 & 0.81 & 0.87  \\
 \midrule

  \multirow{4}{4em}{Code (Software code)} & \textbf{Class} & \textbf{Precision} & \textbf{Recall} & \textbf{AUC}  \\
  \cline{2-5}
  & Non-Control & 0.82 & 0.98 & 0.95  \\
 &  Control & 0.99 & 0.85 & 0.95  \\
 &  Weighted Avg. & 0.92 & 0.90 & 0.95 \\
\bottomrule
\end{tabular}
\label{tab:resultsofmachinelearningprediction}
\end{table}

As shown in Table \ref{tab:resultsofmachinelearningprediction}, for \control commits, the recall was 93\% in comment based classification. 779 out of 841 commits were correctly predicted as \control which were the commits of interest in this study. Similarly, the recall was 85\% in code based classification. 711 out of 841 commits were correctly predicted as \control; this is comparatively less than comment based classification. But the precision was 99\% indicating that the prediction of \noncontrol as \control, statistically called as false positives, were reduced. AUC is the measure of a classifier's ability to distinguish between classes. The higher the AUC value of a classifier, the better the performance of the classifier model at distinguishing between \control commits and \noncontrol commits. Our results have a higher AUC (95\%), indicating our best model has a better performance at classifying the \control commits.

\subsection{Results for RQ2: \RQtwo}

To examine the useful factors in determining the \control commits, we provide our observations and highlight the important facts in a mindmap. In a broader sense, we are aware of two changes: (1) software code change and (2) control code change. The software changes include renaming, refactoring, documentation, moving code to library or other files, print statements for debug, and moving parameter values to settings files for flexible configuration. The control changes include modifications to $K_{p}$ (proportional component), $K_{i}$  (integral component), and $K_{d}$ (derivative component) value changes, resizing oversampling window for sensor data, normalize vector, better filtering, calculation change and coefficients change. However, our paper aims to shed light on the control changes that are often overlooked.

\begin{figure*}
    \centering
    \includegraphics[width=0.85\textwidth]{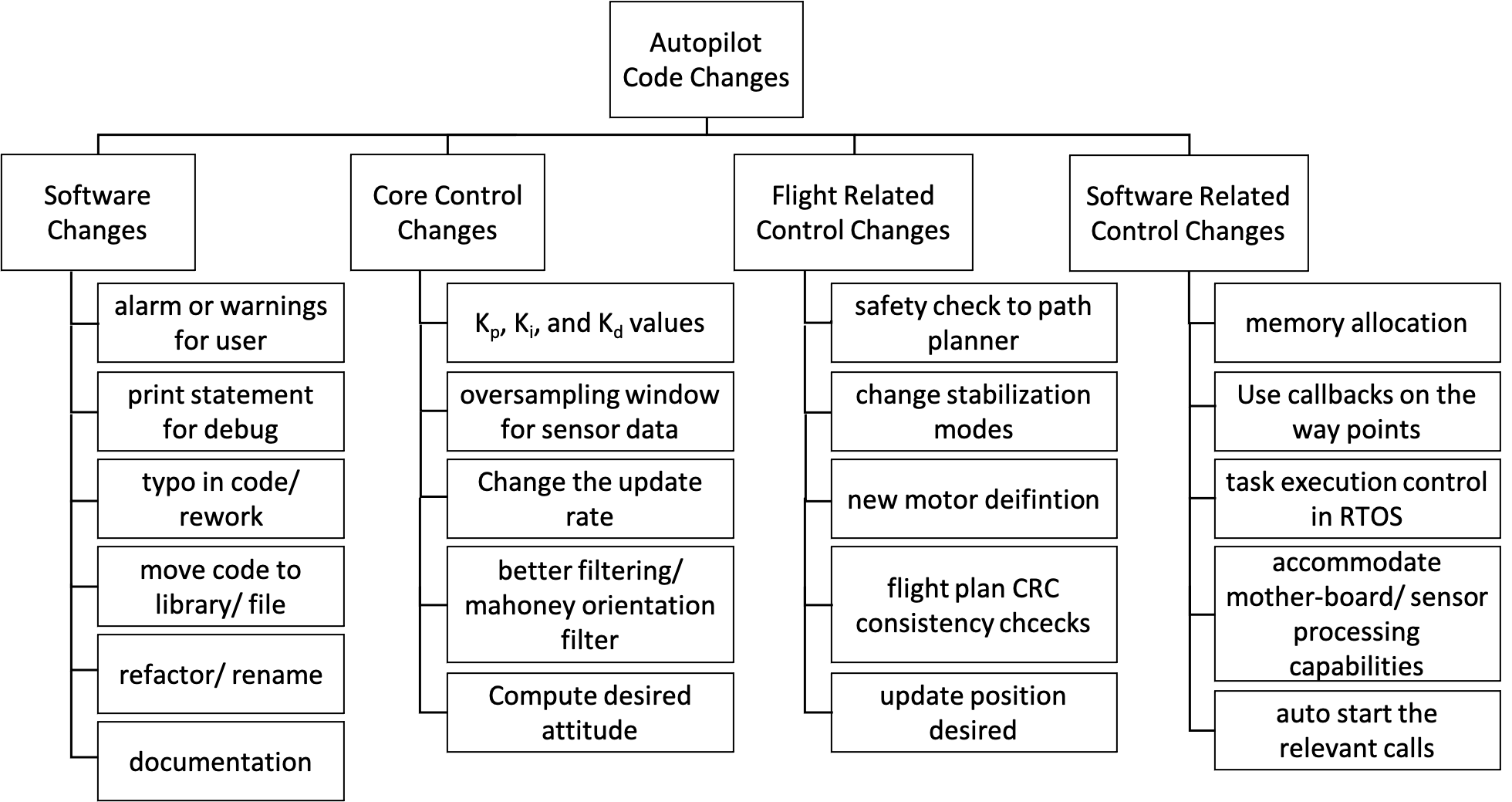}
    \caption{MindMap of Autopilot Control code changes}
    \Description{This figure shows the mindmap of autopilot control code changes with four categories.}
    \label{fig:MindMapAutoPilotControlChanges}
\end{figure*}

Overlooked control code changes can have an indirect impact on control, such as adding flightplan safety checks to pathplanner, a new motor definition for OctoX body frame, an added flight plan CRC (Cyclic Redundency Check) consistency checks, resizing stack sizes that execute tasks in RTOS (Real Time Operating System), using callbacks on the waypoints, and updating desired position. To help characterize these types of changes we provide these observations in a mindmap, as shown in Figure \ref{fig:MindMapAutoPilotControlChanges}. This can be used to enhance the understanding of autopilot control code changes. Recent research has found that mindmaps can be effective as a learning tool \cite{wickramasinghe2011effectiveness, parikh2016effectiveness}. In the following section, we discuss how the mindmap has visually organized the autopilot code change information with examples\footnote{We refer to the examples with commit ID; this directly references real-world developer code changes. You can review these changes and download them by visiting our autopilot research website by following this URL - https://controlsoftware.autopilotresearch.com/CI/controlleridentification.html}.

\textit{Software changes:} This is the easiest to understand and also has no impact on the overall control performance. For example, in commit ID 5484, line 217, the developers have added a standard error print statement to check the work-in-progress code while building simulation firmware for OSX. As part of this commit, they also used PIOS core hardware abstraction layer to compare raw times and convert them to a microsecond value. However, they did not use PIOS wait which provides a micro-second granular delay using the CPU cycle counter. Hence, this code change has no logical control impact.

\textit{Core Control changes:} These changes are typical control software changes. For example, in  commit ID 5390, line 137, the task delay is changed, and in line 54 the waypoint is updated. This change relates to time and space operation of the control and impacts it directly. A control software developer should be able to identify this. The delay of the \textit{pathplanner} task changes from 100 ticks to 20 ticks, effectively the frequency at which the function is called. The waypoints are updated more frequently from the ground control station impacting the control response and performance.

\textit{Flight related Control changes:} The challenging part of this work is to identify the indirect changes, such as affecting the simulation or changing the mode of operation. For example, in commit 6335, line 576, the change allows easy switching between indoor and outdoor mode. As a result only the magnetometer configuration is used for flying without setting the home location impacting the overall sense of vehicle direction and mission completion between various mode of operation.

\textit{Software related Control changes:} These are the most difficult to identify and often overlooked or assumed to be solved by the Control community. These code changes impact the control indirectly such as task order execution, computer architecture memory allocation, but are more subtle and may require deeper understanding of the interaction of computing and control. For example, in commit ID 5520 as provided in the Listing 2, in line 252, this commit introduces a 1 ms timeout to avoid a race condition. During attitude estimation the \textit{accel} queue would not immediately have the data available. The change allows the tasks to wait until the gyroscope data and acceleration data are available for attitude estimation.

\vspace{0.01cm}
\begin{center}
\begin{adjustbox}{width=12cm}
\begin{lstlisting}[escapechar=@,caption={Commit ID 5520 - Code changes in attitude.c file},captionpos=b]
// Wait until the AttitudeRaw object is updated, if a timeout then go to failsafe
@\mytikzmark{rhl1Start}@- xQueueReceive(accelQueue, &ev, 0) != pdTRUE )@\mytikzmark{rhl1End}@
@\mytikzmark{hl2Start}@+ xQueueReceive(accelQueue, &ev, 1/ portTICK_RATE_MS  @\mytikzmark{hl2End}@                         @\mytikzmark{hl3Start}@  )!=pdTRUE)@\mytikzmark{hl3End}@

\end{lstlisting}

\begin{tikzpicture}[remember picture, overlay]
        \redhighlight{rhl1Start}{rhl1End}
        \highlight{hl2Start}{hl2End}
        \highlight{hl3Start}{hl3End}
\end{tikzpicture}

\end{adjustbox}
\end{center}

\vspace{0.01cm}

As an additional example, in commit ID 14182, in line 141, the developer changed the data type to use \textit{enum} instead of uint8\_t. There are two likely reasons \cite{goodrich2011data, Reddit}: (1) The size of an enum is implementation specific; if it is user-defined, you can control the size. This can be important for small buses, small memory systems, or to minimize space when serializing to a disk or a socket. (2) If the information is used in another scope, passed across code boundaries, stored or serialized in some form that requires a specific type, or defined as a bitmask then an enum can improve performance. Especially in embedded code where memory is tight, this technique can improve the data cache hit rate if many accesses are necessary. In a safety-critical autopilot system, where timing is critical, this can heavily impact control performance. This single commit has 14 changed files with 48 additions and 43 deletions.

Our mindmap with the above discussed observation examples helps to make new connections between useful factors to ascertain the control commits and control code changes that are often overlooked. To enhance the understanding of autopilot control code changes, we organized this information into four categories based on the factors in determining the control commits.

\begin{table}[H]
\small
\aboverulesep=0ex
\belowrulesep=0ex
\caption{Results of ArduPilot and Paprazzi UAV as training and LibrePilot as testing for cross-project prediction analysis}
\begin{tabular}{@{}c c c c c c@{}}
 \toprule
 \multirow{4}{4em}{Comment (English sentence)} & \textbf{Class} & \textbf{Precision} & \textbf{Recall} & \textbf{F-Measure} & \textbf{AUC}  \\
 \cline{2-6}
 & Non-Control & 0.54 & 0.38 & 0.45 & 0.67  \\
 &  Control & 0.68 & 0.80 & 0.73 & 0.67  \\
 &  Weighted Avg. & 0.63 & 0.64 & 0.62 & 0.67  \\
 \midrule

  \multirow{4}{4em}{Code (Software code)} & \textbf{Class} & \textbf{Precision} & \textbf{Recall} & \textbf{F-Measure} & \textbf{AUC}  \\
  \cline{2-6}
  & Non-Control & 0.67 & 0.50 & 0.57 & 0.65  \\
 &  Control & 0.73 & 0.84 & 0.76 & 0.67  \\
 &  Weighted Avg. & 0.71 & 0.71 & 0.70 & 0.66 \\
\bottomrule
\end{tabular}
\label{tab:crossprojectresultsofmachinelearningprediction}
\end{table}

\subsection{Results for RQ3: \RQthree}

In RQ1, we tested our machine learning algorithms using a 10-fold cross-validation with all our data (1435 commits). However, considering other open source autopilot software projects that may not have historical data to perform any significant training, we perform cross-project prediction analysis by training the algorithms on the dataset from our previous work  \cite{Balasubramaniam2020iccps} (this dataset contains \ardupilot \ and \paparazzi) and then testing the resulting classifier on the newly added \librepilot \ dataset. Cross-project prediction analysis has been developed and investigated in other areas of software engineering, such as defect prediction \cite{ma2012transfer, turhan2011empirical, zimmermann2009cross}. However, investigating the applicability of cross-project control commits is novel. We followed the method used by Rahman \emph{et al.} \cite{rahman2013and} to perform cross-project control commit prediction analysis. To test the portability, Rahman \emph{et al.} evaluated machine learning models trained on one project on all releases of other projects, ignoring time-ordering. We adopt this method by considering \ardupilot \ and \paparazzi \ as one project and the added \librepilot \ as a different project to perform cross-project control commit prediction analysis.

Table \ref{tab:crossprojectresultsofmachinelearningprediction} shows the result of our best performing machine learning algorithms using Auto-WEKA for different sets of evaluation metrics (precision, recall, F-Measure and AUC). We added the F-Measure metric to this test as it provides intuition on how precise the classifier is. The overall prediction performance difference is considerable compared to RQ1 with AUC of 0.67 and an F-Measure of 0.76. Although we can train across projects, the comment based prediction and code based prediction had a performance decline compared to RQ1.

Our findings, based on precision, recall, F-Measure and AUC, indicate that the comment based prediction seems to be less stable compared to code based prediction. One of the reasons may be that all the developers involved in \ardupilot, \paparazzi, and \librepilot \ are different in the comment based prediction. As a result, their writing style differed from one developer to another. Moreover, checking for incomplete sentences or verification of meaning in the sentences are not strictly enforced. It is also important to note that most of the comments are short and not as detailed as they might be in a manual or other documentation. On the other hand, compared to comment based prediction, the code changes present in the code based prediction had valuable details because: (i) codes must follow the strict rules of programming, (ii) codes must be checked for errors and testing results, and (iii) codes may often provide additional information about the characteristics of the surrounding program code. This suggests leveraging a cross project approach using code has fewer factors tied to influence machine learning model prediction.

\section{Threats to Validity}
\label{sec:threats}

We have taken care to ensure that our results are unbiased, and have tried to eliminate the effects of human errors. Nevertheless, in this section we discuss threats to validity for our study.

\textit{External validity:} These are threats that concern the generalization of our findings. Our research findings are focused on three autopilot control software projects. This choice was opportunistic in that \ardupilot, \paparazzi, and \librepilot \ have been widely deployed and are open-source, so findings in these code bases can still be valid for similar systems (e.g., PX4 \cite{Pixhawk}, BetaFlight \cite{Betaflight}). Likewise, even though the cost of analyzing hundreds of commits limited the scope of files studied, those files perform different controller tasks and were designed by different groups of developers. As a result, we anticipate these findings will also apply to other files designed by other developers. We also acknowledge that the granularity of changes we studied (i.e., commits) may not expose all code changes made by developers.

To support reproducibility: (1) we have used an open source version control and source code management functionality, GitHub, (2) we used an open source knowledge analysis tool that has the collection of machine learning algorithms, WEKA, and (3) developed a project website hosting all the labeled datasets and machine learning models. Researchers can download our machine learning models\footnote{You can review and download the datasets and Machine learning models by visiting our autopilot research website by following this URL - https://controlsoftware.autopilotresearch.com/CI/controlleridentification.html} and use our database to get the same results and possibly apply on new auto pilot software projects.

\textit{Internal validity:} These are threats that concern uncontrolled factors that may have affected our results. Since we used our manual analysis approach to figure out if a code change impacts the control code or not, we may have missed some of the control code changes. However, we took precaution by reviewing the code changes by multiple researchers to label the code changes as \control or not. Such judgment calls are subject to many biases, which we tried to reduce by defining clear criteria for filtering and classification, by having multiple authors check different parts of the results, and by iterating and revisiting the results. However, it is still possible we may have missed or mislabelled some of the control code changes as \noncontrol. To overcome this, we also used the inter-rater reliability using Cohen's Kappa $\kappa$ to show the manual label agreement by chance. We have explained the Kappa calculation process and agreement results in our methodology section. Our manual labeling agreement was between different researchers with 10\% of the commits to validate our finding, and the percentage agreement is 0.93 while the Kappa is 0.84 — a considerable reduction; the greater the expected chance agreement, the lower the resulting value of the kappa. This can be interpreted as almost perfect agreement.

\textit{Construct validity:} These are threats that concern our metrics and measures. Regarding the evaluation of the classification techniques, we used the standard performance metrics Precision, Recall, F-Measure, and AUC. We used widely-used autopilot software projects along with a large dataset of \control commits (841) and \noncontrol commits (594), which has preserved code changes for more than 10 years. Although this cannot serve for forming universal claims, it injects realism in our analysis as the control commits have been delivered in widely used real-life projects with elaborate complex functionalities delivered to hundreds of thousands of users.

\section{Related Work}
\label{sec:background}

In this section, we provide a discussion of the related efforts in the control software area and examine them in the light of our research.

\subsection{Safety and Machine Learning}
Machine learning algorithms are increasingly used in the control system of autonomous cyber-physical systems, such as self-driving cars, to make intelligent navigation decisions in real-time without any human input. Varshney \emph{et al.} \cite{varshney2017safety} discuss strategies for increasing safety in terms of harm, risk, and uncertainty and building upon it in the machine learning context. Also, Khan \emph{et al.} \cite{khan2020rigorous} introduce a rigorous method of machine learning for secure and autonomous Cyber Physical Systems. Pereira \emph{et al.} \cite{pereira2020challenges} present the challenges during the design and development of a system with an integrated Machine Learning algorithm. They also discuss the approaches for safety engineering and certification of Machine Learning-based systems. Different from all prior work, this paper focuses on using machine learning algorithms during the control software development process to provide insight into the evolution of control software and the impacts thereof.

\subsection{Bug detection and Machine Learning}
Building bug-free autopilot control software continues to be a very significant challenge. Huang \emph{et al.} \cite{huang2016applying} apply Machine Learning for run-time bug detection in aviation software. Kim \emph{et al.} \cite{kim2020control} presents a cross-domain robotic aerial vehicles post-accident investigation tool that localizes program-level root causes of accidents, based on robotic aerial vehicles control model and enhanced in-flight logs. Even though our technique does not directly target detecting bugs, it takes important first steps in automating the identification and isolation of the safety-critical control-related software in, by and large autopilot software projects.

\subsection{Model-based design strategies}
Model-based design strategies ideally create a 1:1 correspondence between the model and the software \cite{zimmer2015ramifications, porter2008towards, erkkinen2009model}. This is done for safety-critical systems by: (1) building models in a numeric computer environment (e.g., MATLAB, Simulink, Stateflow, or other tools), (2) verifying these models, and then (3) autogenerating corresponding code. The code synthesis tool often must be certified and adhere to standards (e.g., DO-178C) \cite{rierson2017developing, cofer2014333} to produce provably correct results. While this strategy links the model and autogenerated software, it may only exist in domain-specific applications \cite{karsai2003model}, and may not provide guarantees for third-party supporting software libraries, drivers, or other specialized pieces of code used in the development of the system, or may be otherwise incomplete. In addition, the vast majority of autopilot control systems, including Unmanned Air Systems, are typically not developed using a model-based design strategy, but rather, use hand coded controllers, such as \ardupilot for which there may be no mathematical or computer model at all. Hence, our work could potentially bridge the gap by identifying the control related code changes during the development process.

\subsection{Security and vulnerability}

As unmanned robotic system usage is increasingly popular, another set of researchers aims to solve the challenges of malicious attacks and mitigate system vulnerability \cite{agnew2024enhanced, YAACOUB2020100218, MEKDAD2023109626}. Mohamed \emph{et al.} \cite{mohamed2023employing} authors discuss the usage of advanced cyber penetration tools for criminal network surveillance. Another vital source code analysis technique is taint analysis \cite{newsome2005dynamic, cai2016sworddta}. It helps to identify the flow of sensitive data through a program. Taint analysis could be a complementary technique to our current work. One such application uses a watch list of control variables to potentially capture core control changes shown in Figure \ref{fig:MindMapAutoPilotControlChanges}. However, we may miss out on flight-related control changes and software-related code changes. These overlooked code changes can indirectly impact control. Controllers, such as PID, serve as the heart of controlling the movement of vehicles. Our proposed framework can serve as a first step in identifying these control code changes.

\subsection{Software engineering}

The software engineering community has developed a wide range of techniques to cope with the challenges involved in validating and verifying the safety and security of safety-critical systems, including control software (e.g., \cite{majumdar2013compositional, braberman2013controller, matinnejad2015search, henzinger1997hytech, kwiatkowska2007controller}), or their sound applications to assist in self-adaptation \cite{filieri2014automated}.
Among others, Jackson \cite{jackson2019certified} discusses a new architectural pattern called Certified control that is used for achieving high assurance of safety in autonomous cars. Simone \emph{et al.} \cite{li2022embedding} and Peng \emph{et al.} \cite{baldi2022ardupilot} discuss embedding adaptation features in the \ardupilot \ control structure, and their software-in-the-loop experiments show improved performance.
Unfortunately, outside of highly regulated safety-critical systems, the application of the majority of these strategies is limited due to their high costs. This is particularly noticeable in the extremely active Unmanned Air System industry where open source autopilot control systems (e.g., \ardupilot \ \cite{ArduPilot}, \paparazzi \ \cite{PaparazziUAV}, \librepilot \ \cite{LibrePilot}, PX4 \cite{Pixhawk}) are used extensively on various types of hardware with contrastingly very light, or no regulations in their design and test processes.

\section{Conclusions and Future Work}
\label{sec:conclusions}

Identifying safety-critical control software, its boundaries with other embedded software in the system could help developers isolate, test, and verify control implementation, and improve control software development. In this work, we have directly studied the code changes in three different dominant open-source control software suites, \ardupilot, \paparazzi, and \librepilot, used extensively in safety-critical UAS. Our novel framework addresses the key foundational opportunity to identify, extract, examine, and measure the changes made to the control software, paving the way for meeting future challenges. To facilitate the rapid study of control software evolution we built a machine learning tool that can automatically identify the control code change with an accuracy of 0.95.

In future work, we hope to develop design-time and run-time solutions that isolate impacts of verified autogenerated control code from code external to that process and vice versa. As we learn more about control code changes we envision a supplementing set of control design strategies and theory for how to build improved computer-controlled systems, an increase in developer tools suited for control code, and improved test suite generation. A deeper understanding of the types and quantity of control changes can help the control and software communities develop new models and development strategies to maintain the integrity of key properties verified in the model and/or software.

\section{ACKNOWLEDGMENT}
\label{sec:acknowledgement}
This work was partially supported by the following awards: National Science Foundation CNS-2047971, CCF-1755890, CCF-1618132, and CCF-2139845, and OAC-2221648, and United States Department of Agriculture (USDA) \#2023-67021-38977. Any opinions, findings, conclusions, or recommendations expressed in this material are those of the authors and do not necessarily reflect the views of these agencies.

\bibliographystyle{ACM-Reference-Format}
\bibliography{acmart}


\begin{thebibliography}{60}


\ifx \showCODEN    \undefined \def \showCODEN     #1{\unskip}     \fi
\ifx \showISBNx    \undefined \def \showISBNx     #1{\unskip}     \fi
\ifx \showISBNxiii \undefined \def \showISBNxiii  #1{\unskip}     \fi
\ifx \showISSN     \undefined \def \showISSN      #1{\unskip}     \fi
\ifx \showLCCN     \undefined \def \showLCCN      #1{\unskip}     \fi
\ifx \shownote     \undefined \def \shownote      #1{#1}          \fi
\ifx \showarticletitle \undefined \def \showarticletitle #1{#1}   \fi
\ifx \showURL      \undefined \def \showURL       {\relax}        \fi
\providecommand\bibfield[2]{#2}
\providecommand\bibinfo[2]{#2}
\providecommand\natexlab[1]{#1}
\providecommand\showeprint[2][]{arXiv:#2}

\bibitem[Agnew et~al\mbox{.}(2024)]%
        {agnew2024enhanced}
\bibfield{author}{\bibinfo{person}{Dennis Agnew}, \bibinfo{person}{Alvaro
  Del~Aguila}, {and} \bibinfo{person}{Janise McNair}.}
  \bibinfo{year}{2024}\natexlab{}.
\newblock \showarticletitle{Enhanced Network Metric Prediction for Machine
  Learning-based Cyber Security of a Software-Defined UAV Relay Network}.
\newblock \bibinfo{journal}{\emph{IEEE Access}}  \bibinfo{volume}{12}
  (\bibinfo{year}{2024}), \bibinfo{pages}{54202--54219}.
\newblock


\bibitem[Aha et~al\mbox{.}(1991)]%
        {NearestNeighbor_aha1991instance}
\bibfield{author}{\bibinfo{person}{David~W Aha}, \bibinfo{person}{Dennis
  Kibler}, {and} \bibinfo{person}{Marc~K Albert}.}
  \bibinfo{year}{1991}\natexlab{}.
\newblock \showarticletitle{Instance-based learning algorithms}.
\newblock \bibinfo{journal}{\emph{Machine learning}} \bibinfo{volume}{6},
  \bibinfo{number}{1} (\bibinfo{year}{1991}), \bibinfo{pages}{37--66}.
\newblock


\bibitem[Anish et~al\mbox{.}(2016)]%
        {anish2016probing}
\bibfield{author}{\bibinfo{person}{Preethu~Rose Anish}, \bibinfo{person}{Balaji
  Balasubramaniam}, \bibinfo{person}{Abhishek Sainani}, \bibinfo{person}{Jane
  Cleland-Huang}, \bibinfo{person}{Maya Daneva}, \bibinfo{person}{Roel~J
  Wieringa}, {and} \bibinfo{person}{Smita Ghaisas}.}
  \bibinfo{year}{2016}\natexlab{}.
\newblock \showarticletitle{Probing for requirements knowledge to stimulate
  architectural thinking}. In \bibinfo{booktitle}{\emph{Proceedings of the 38th
  International Conference on Software Engineering (ICSE)}}.
  \bibinfo{publisher}{IEE}, \bibinfo{address}{Austin, Texas},
  \bibinfo{pages}{843--854}.
\newblock


\bibitem[ArduPilot(2024)]%
        {ArduPilot}
\bibfield{author}{\bibinfo{person}{ArduPilot}.}
  \bibinfo{year}{2024}\natexlab{}.
\newblock \bibinfo{title}{ArduPilot Open Source Autopilot}.
\newblock \bibinfo{howpublished}{\url{https://ardupilot.org/}}.
\newblock
\newblock
\shownote{Accessed: 2024-04-30}.


\bibitem[Balasubramaniam et~al\mbox{.}(2020)]%
        {Balasubramaniam2020iccps}
\bibfield{author}{\bibinfo{person}{Balaji Balasubramaniam},
  \bibinfo{person}{Hamid Bagheri}, \bibinfo{person}{Sebastian Elbaum}, {and}
  \bibinfo{person}{Justin Bradley}.} \bibinfo{year}{2020}\natexlab{}.
\newblock \showarticletitle{Investigating Controller Evolution and Divergence
  through Mining and Mutation}. In \bibinfo{booktitle}{\emph{2020 ACM/IEEE 11th
  International Conference on Cyber-Physical Systems (ICCPS)}}.
  \bibinfo{publisher}{IEEE}, \bibinfo{address}{Sydney, Australia},
  \bibinfo{pages}{151--161}.
\newblock
\href{https://doi.org/10.1109/ICCPS48487.2020.00022}{doi:\nolinkurl{10.1109/ICCPS48487.2020.00022}}


\bibitem[Baldi et~al\mbox{.}(2022)]%
        {baldi2022ardupilot}
\bibfield{author}{\bibinfo{person}{Simone Baldi}, \bibinfo{person}{Danping
  Sun}, \bibinfo{person}{Xin Xia}, \bibinfo{person}{Guopeng Zhou}, {and}
  \bibinfo{person}{Di Liu}.} \bibinfo{year}{2022}\natexlab{}.
\newblock \showarticletitle{ArduPilot-based adaptive autopilot: Architecture
  and software-in-the-loop experiments}.
\newblock \bibinfo{journal}{\emph{IEEE Trans. Aerospace Electron. Systems}}
  \bibinfo{volume}{58}, \bibinfo{number}{5} (\bibinfo{year}{2022}),
  \bibinfo{pages}{4473--4485}.
\newblock


\bibitem[Bernstein et~al\mbox{.}(2007)]%
        {bernstein2007improving}
\bibfield{author}{\bibinfo{person}{Abraham Bernstein},
  \bibinfo{person}{Jayalath Ekanayake}, {and} \bibinfo{person}{Martin
  Pinzger}.} \bibinfo{year}{2007}\natexlab{}.
\newblock \showarticletitle{Improving defect prediction using temporal features
  and non linear models}. In \bibinfo{booktitle}{\emph{Ninth international
  workshop on Principles of software evolution: in conjunction with the 6th
  ESEC/FSE joint meeting}}. \bibinfo{publisher}{Association for Computing
  Machinery}, \bibinfo{address}{Dubrovnik, Croatia}, \bibinfo{pages}{11--18}.
\newblock


\bibitem[Betaflight(2024)]%
        {Betaflight}
\bibfield{author}{\bibinfo{person}{Betaflight}.}
  \bibinfo{year}{2024}\natexlab{}.
\newblock \bibinfo{title}{Betaflight Flight Controller Software (firmware)}.
\newblock \bibinfo{howpublished}{\url{https://betaflight.com/}}.
\newblock
\newblock
\shownote{Accessed: 2024-04-30}.


\bibitem[Braberman et~al\mbox{.}(2013)]%
        {braberman2013controller}
\bibfield{author}{\bibinfo{person}{Victor Braberman}, \bibinfo{person}{Nicolas
  D'Ippolito}, \bibinfo{person}{Nir Piterman}, \bibinfo{person}{Daniel Sykes},
  {and} \bibinfo{person}{Sebastian Ucriitel}.} \bibinfo{year}{2013}\natexlab{}.
\newblock \showarticletitle{Controller synthesis: From modelling to enactment}.
  In \bibinfo{booktitle}{\emph{2013 35th International Conference on Software
  Engineering (ICSE)}}. IEEE, \bibinfo{publisher}{IEEE}, \bibinfo{address}{San
  Francisco, California, USA}, \bibinfo{pages}{1347--1350}.
\newblock


\bibitem[Breiman(2001)]%
        {RandomForest_breiman2001random}
\bibfield{author}{\bibinfo{person}{Leo Breiman}.}
  \bibinfo{year}{2001}\natexlab{}.
\newblock \showarticletitle{Random forests}.
\newblock \bibinfo{journal}{\emph{Machine learning}} \bibinfo{volume}{45},
  \bibinfo{number}{1} (\bibinfo{year}{2001}), \bibinfo{pages}{5--32}.
\newblock


\bibitem[Brochu et~al\mbox{.}(2010)]%
        {brochu2010tutorial}
\bibfield{author}{\bibinfo{person}{Eric Brochu}, \bibinfo{person}{Vlad~M Cora},
  {and} \bibinfo{person}{Nando De~Freitas}.} \bibinfo{year}{2010}\natexlab{}.
\newblock \bibinfo{title}{A tutorial on Bayesian optimization of expensive cost
  functions, with application to active user modeling and hierarchical
  reinforcement learning}.
\newblock


\bibitem[Cai et~al\mbox{.}(2016)]%
        {cai2016sworddta}
\bibfield{author}{\bibinfo{person}{Jun Cai}, \bibinfo{person}{Peng Zou},
  \bibinfo{person}{Jinxin Ma}, {and} \bibinfo{person}{Jun He}.}
  \bibinfo{year}{2016}\natexlab{}.
\newblock \showarticletitle{SwordDTA: A dynamic taint analysis tool for
  software vulnerability detection}.
\newblock \bibinfo{journal}{\emph{Wuhan University Journal of Natural
  Sciences}} \bibinfo{volume}{21}, \bibinfo{number}{1} (\bibinfo{year}{2016}),
  \bibinfo{pages}{10--20}.
\newblock


\bibitem[Cofer and Miller(2014)]%
        {cofer2014333}
\bibfield{author}{\bibinfo{person}{Darren Cofer} {and} \bibinfo{person}{Steven
  Miller}.} \bibinfo{year}{2014}\natexlab{}.
\newblock \showarticletitle{DO-333 certification case studies}. In
  \bibinfo{booktitle}{\emph{NASA Formal Methods Symposium}}. Springer,
  \bibinfo{publisher}{Springer}, \bibinfo{address}{Houston, Texas, USA},
  \bibinfo{pages}{1--15}.
\newblock


\bibitem[Di~Nucci et~al\mbox{.}(2017)]%
        {di2017developer}
\bibfield{author}{\bibinfo{person}{Dario Di~Nucci}, \bibinfo{person}{Fabio
  Palomba}, \bibinfo{person}{Giuseppe De~Rosa}, \bibinfo{person}{Gabriele
  Bavota}, \bibinfo{person}{Rocco Oliveto}, {and} \bibinfo{person}{Andrea
  De~Lucia}.} \bibinfo{year}{2017}\natexlab{}.
\newblock \showarticletitle{A developer centered bug prediction model}.
\newblock \bibinfo{journal}{\emph{IEEE Transactions on Software Engineering}}
  \bibinfo{volume}{44}, \bibinfo{number}{1} (\bibinfo{year}{2017}),
  \bibinfo{pages}{5--24}.
\newblock


\bibitem[Erkkinen and Potter(2009)]%
        {erkkinen2009model}
\bibfield{author}{\bibinfo{person}{Tom Erkkinen} {and} \bibinfo{person}{Bill
  Potter}.} \bibinfo{year}{2009}\natexlab{}.
\newblock \showarticletitle{Model-Based Design for {{DO}}-{{178B}} with
  Qualified Tools}. In \bibinfo{booktitle}{\emph{{{AIAA Modeling}} and
  {{Simulation Technologies Conference}} and {{Exhibit}}}}.
  \bibinfo{publisher}{American Institute of Aeronautics and Astronautics Inc.
  (AIAA)}, \bibinfo{address}{Chicago, Illinois, USA}.
\newblock


\bibitem[Feurer et~al\mbox{.}(2019)]%
        {feurer2019auto}
\bibfield{author}{\bibinfo{person}{Matthias Feurer}, \bibinfo{person}{Aaron
  Klein}, \bibinfo{person}{Katharina Eggensperger},
  \bibinfo{person}{Jost~Tobias Springenberg}, \bibinfo{person}{Manuel Blum},
  {and} \bibinfo{person}{Frank Hutter}.} \bibinfo{year}{2019}\natexlab{}.
\newblock \showarticletitle{Auto-sklearn: efficient and robust automated
  machine learning}.
\newblock In \bibinfo{booktitle}{\emph{Automated Machine Learning}}.
  \bibinfo{publisher}{Springer, Cham}, \bibinfo{address}{Gewerbestrasse 11,
  6330 Cham, Switzerland}, \bibinfo{pages}{113--134}.
\newblock


\bibitem[Filieri et~al\mbox{.}(2014)]%
        {filieri2014automated}
\bibfield{author}{\bibinfo{person}{Antonio Filieri}, \bibinfo{person}{Henry
  Hoffmann}, {and} \bibinfo{person}{Martina Maggio}.}
  \bibinfo{year}{2014}\natexlab{}.
\newblock \showarticletitle{Automated design of self-adaptive software with
  control-theoretical formal guarantees}. In
  \bibinfo{booktitle}{\emph{Proceedings of the 36th International Conference on
  Software Engineering}}. \bibinfo{publisher}{Association for Computing
  Machinery}, \bibinfo{address}{Hyderabad, India}, \bibinfo{pages}{299--310}.
\newblock


\bibitem[Giger et~al\mbox{.}(2012)]%
        {giger2012method}
\bibfield{author}{\bibinfo{person}{Emanuel Giger}, \bibinfo{person}{Marco
  D'Ambros}, \bibinfo{person}{Martin Pinzger}, {and} \bibinfo{person}{Harald~C
  Gall}.} \bibinfo{year}{2012}\natexlab{}.
\newblock \showarticletitle{Method-level bug prediction}. In
  \bibinfo{booktitle}{\emph{Proceedings of the 2012 ACM-IEEE International
  Symposium on Empirical Software Engineering and Measurement}}. IEEE,
  \bibinfo{publisher}{IEEE}, \bibinfo{address}{Lund, Sweden},
  \bibinfo{pages}{171--180}.
\newblock


\bibitem[Giger et~al\mbox{.}(2011)]%
        {giger2011comparing}
\bibfield{author}{\bibinfo{person}{Emanuel Giger}, \bibinfo{person}{Martin
  Pinzger}, {and} \bibinfo{person}{Harald~C Gall}.}
  \bibinfo{year}{2011}\natexlab{}.
\newblock \showarticletitle{Comparing fine-grained source code changes and code
  churn for bug prediction}. In \bibinfo{booktitle}{\emph{Proceedings of the
  8th Working Conference on Mining Software Repositories}}.
  \bibinfo{publisher}{Association for Computing Machinery},
  \bibinfo{address}{Waikiki, Honolulu, HI, USA}, \bibinfo{pages}{83--92}.
\newblock


\bibitem[Goodrich et~al\mbox{.}(2011)]%
        {goodrich2011data}
\bibfield{author}{\bibinfo{person}{Michael~T Goodrich},
  \bibinfo{person}{Roberto Tamassia}, {and} \bibinfo{person}{David~M Mount}.}
  \bibinfo{year}{2011}\natexlab{}.
\newblock \bibinfo{booktitle}{\emph{Data structures and algorithms in C++}}.
\newblock \bibinfo{publisher}{John Wiley \& Sons}, \bibinfo{address}{605 Third
  Ave. New York NY 10158 USA}.
\newblock


\bibitem[Hall and Munson(2000)]%
        {hall2000software}
\bibfield{author}{\bibinfo{person}{Gregory~A Hall} {and}
  \bibinfo{person}{John~C Munson}.} \bibinfo{year}{2000}\natexlab{}.
\newblock \showarticletitle{Software evolution: code delta and code churn}.
\newblock \bibinfo{journal}{\emph{Journal of Systems and Software}}
  \bibinfo{volume}{54}, \bibinfo{number}{2} (\bibinfo{year}{2000}),
  \bibinfo{pages}{111--118}.
\newblock


\bibitem[Henzinger et~al\mbox{.}(1997)]%
        {henzinger1997hytech}
\bibfield{author}{\bibinfo{person}{Thomas~A Henzinger},
  \bibinfo{person}{Pei-Hsin Ho}, {and} \bibinfo{person}{Howard Wong-Toi}.}
  \bibinfo{year}{1997}\natexlab{}.
\newblock \showarticletitle{HyTech: A model checker for hybrid systems}.
\newblock \bibinfo{journal}{\emph{International Journal on Software Tools for
  Technology Transfer}} \bibinfo{volume}{1}, \bibinfo{number}{1-2}
  (\bibinfo{year}{1997}), \bibinfo{pages}{110--122}.
\newblock


\bibitem[Huang et~al\mbox{.}(2016)]%
        {huang2016applying}
\bibfield{author}{\bibinfo{person}{Hu Huang}, \bibinfo{person}{Samuel Guyer},
  {and} \bibinfo{person}{Jason Rife}.} \bibinfo{year}{2016}\natexlab{}.
\newblock \showarticletitle{Applying machine learning for run-time bug
  detection in aviation software}.
\newblock In \bibinfo{booktitle}{\emph{AIAA Infotech@ Aerospace}}.
  \bibinfo{publisher}{AIAA Infotech@Aerospace}, \bibinfo{address}{San Diego,
  California, USA}, \bibinfo{pages}{0482}.
\newblock


\bibitem[Jackson et~al\mbox{.}(2019)]%
        {jackson2019certified}
\bibfield{author}{\bibinfo{person}{Daniel Jackson}, \bibinfo{person}{Jonathan
  DeCastro}, \bibinfo{person}{Soonho Kong}, \bibinfo{person}{Dimitrios
  Koutentakis}, \bibinfo{person}{AF Leong}, \bibinfo{person}{Armando
  Solar-Lezama}, \bibinfo{person}{Mike Wang}, {and} \bibinfo{person}{Xin
  Zhang}.} \bibinfo{year}{2019}\natexlab{}.
\newblock \showarticletitle{Certified Control for Self-Driving Cars.}. In
  \bibinfo{booktitle}{\emph{DARS 2019: 4th Workshop On The Design And Analysis
  Of Robust Systems}}. \bibinfo{publisher}{Springer}, \bibinfo{address}{New
  York, New York, USA}.
\newblock


\bibitem[Karsai et~al\mbox{.}(2003)]%
        {karsai2003model}
\bibfield{author}{\bibinfo{person}{Gabor Karsai}, \bibinfo{person}{Janos
  Sztipanovits}, \bibinfo{person}{Akos Ledeczi}, {and} \bibinfo{person}{Ted
  Bapty}.} \bibinfo{year}{2003}\natexlab{}.
\newblock \showarticletitle{Model-integrated development of embedded software}.
\newblock \bibinfo{journal}{\emph{Proc. IEEE}} \bibinfo{volume}{91},
  \bibinfo{number}{1} (\bibinfo{year}{2003}), \bibinfo{pages}{145--164}.
\newblock


\bibitem[Khan et~al\mbox{.}(2020)]%
        {khan2020rigorous}
\bibfield{author}{\bibinfo{person}{Muhammad~Taimoor Khan},
  \bibinfo{person}{Dimitrios Serpanos}, \bibinfo{person}{Howard Shrobe}, {and}
  \bibinfo{person}{Muhammad~Murtaza Yousuf}.} \bibinfo{year}{2020}\natexlab{}.
\newblock \showarticletitle{Rigorous machine learning for secure and autonomous
  cyber physical systems}. In \bibinfo{booktitle}{\emph{2020 25th IEEE
  International Conference on Emerging Technologies and Factory Automation
  (ETFA)}}, Vol.~\bibinfo{volume}{1}. IEEE, \bibinfo{publisher}{IEEE},
  \bibinfo{address}{Vienna, Austria}, \bibinfo{pages}{1815--1819}.
\newblock


\bibitem[Kim et~al\mbox{.}(2020)]%
        {kim2020control}
\bibfield{author}{\bibinfo{person}{Taegyu Kim}, \bibinfo{person}{Chung~Hwan
  Kim}, \bibinfo{person}{Altay Ozen}, \bibinfo{person}{Fan Fei},
  \bibinfo{person}{Zhan Tu}, \bibinfo{person}{Xiangyu Zhang},
  \bibinfo{person}{Xinyan Deng}, \bibinfo{person}{Dave~Jing Tian}, {and}
  \bibinfo{person}{Dongyan Xu}.} \bibinfo{year}{2020}\natexlab{}.
\newblock \showarticletitle{From Control Model to Program: Investigating
  Robotic Aerial Vehicle Accidents with $\{$MAYDAY$\}$}. In
  \bibinfo{booktitle}{\emph{29th $\{$USENIX$\}$ Security Symposium
  ($\{$USENIX$\}$ Security 20)}}. \bibinfo{publisher}{$\{$USENIX$\}$
  Association}, \bibinfo{address}{Online}, \bibinfo{pages}{913--930}.
\newblock


\bibitem[Kotthoff et~al\mbox{.}(2019)]%
        {kotthoff2019auto}
\bibfield{author}{\bibinfo{person}{Lars Kotthoff}, \bibinfo{person}{Chris
  Thornton}, \bibinfo{person}{Holger~H Hoos}, \bibinfo{person}{Frank Hutter},
  {and} \bibinfo{person}{Kevin Leyton-Brown}.} \bibinfo{year}{2019}\natexlab{}.
\newblock \showarticletitle{Auto-WEKA: Automatic model selection and
  hyperparameter optimization in WEKA}.
\newblock In \bibinfo{booktitle}{\emph{Automated Machine Learning}}.
  \bibinfo{publisher}{Springer, Cham}, \bibinfo{address}{Gewerbestrasse 11,
  6330 Cham, Switzerland}, \bibinfo{pages}{81--95}.
\newblock


\bibitem[Kuo et~al\mbox{.}(2013)]%
        {kuo2013kernel}
\bibfield{author}{\bibinfo{person}{Bor-Chen Kuo}, \bibinfo{person}{Hsin-Hua
  Ho}, \bibinfo{person}{Cheng-Hsuan Li}, \bibinfo{person}{Chih-Cheng Hung},
  {and} \bibinfo{person}{Jin-Shiuh Taur}.} \bibinfo{year}{2013}\natexlab{}.
\newblock \showarticletitle{A kernel-based feature selection method for SVM
  with RBF kernel for hyperspectral image classification}.
\newblock \bibinfo{journal}{\emph{IEEE Journal of Selected Topics in Applied
  Earth Observations and Remote Sensing}} \bibinfo{volume}{7},
  \bibinfo{number}{1} (\bibinfo{year}{2013}), \bibinfo{pages}{317--326}.
\newblock


\bibitem[Kwiatkowska et~al\mbox{.}(2007)]%
        {kwiatkowska2007controller}
\bibfield{author}{\bibinfo{person}{Marta Kwiatkowska}, \bibinfo{person}{Gethin
  Norman}, {and} \bibinfo{person}{David Parker}.}
  \bibinfo{year}{2007}\natexlab{}.
\newblock \showarticletitle{Controller dependability analysis by probabilistic
  model checking}.
\newblock \bibinfo{journal}{\emph{Control Engineering Practice}}
  \bibinfo{volume}{15}, \bibinfo{number}{11} (\bibinfo{year}{2007}),
  \bibinfo{pages}{1427--1434}.
\newblock


\bibitem[Li et~al\mbox{.}(2022)]%
        {li2022embedding}
\bibfield{author}{\bibinfo{person}{Peng Li}, \bibinfo{person}{Di Liu},
  \bibinfo{person}{Xin Xia}, {and} \bibinfo{person}{Simone Baldi}.}
  \bibinfo{year}{2022}\natexlab{}.
\newblock \showarticletitle{Embedding adaptive features in the ardupilot
  control architecture for unmanned aerial vehicles}. In
  \bibinfo{booktitle}{\emph{2022 IEEE 61st Conference on Decision and Control
  (CDC)}}. IEEE, \bibinfo{publisher}{IEEE}, \bibinfo{address}{Cancun, Mexico},
  \bibinfo{pages}{3773--3780}.
\newblock


\bibitem[LibrePilot(2024)]%
        {LibrePilot}
\bibfield{author}{\bibinfo{person}{LibrePilot}.}
  \bibinfo{year}{2024}\natexlab{}.
\newblock \bibinfo{title}{LibrePilot}.
\newblock \bibinfo{howpublished}{\url{https: //https://www.librepilot.org/}}.
\newblock
\newblock
\shownote{Accessed: 2024-04-30}.


\bibitem[Ma et~al\mbox{.}(2012)]%
        {ma2012transfer}
\bibfield{author}{\bibinfo{person}{Ying Ma}, \bibinfo{person}{Guangchun Luo},
  \bibinfo{person}{Xue Zeng}, {and} \bibinfo{person}{Aiguo Chen}.}
  \bibinfo{year}{2012}\natexlab{}.
\newblock \showarticletitle{Transfer learning for cross-company software defect
  prediction}.
\newblock \bibinfo{journal}{\emph{Information and Software Technology}}
  \bibinfo{volume}{54}, \bibinfo{number}{3} (\bibinfo{year}{2012}),
  \bibinfo{pages}{248--256}.
\newblock


\bibitem[Majumdar et~al\mbox{.}(2013)]%
        {majumdar2013compositional}
\bibfield{author}{\bibinfo{person}{Rupak Majumdar}, \bibinfo{person}{Indranil
  Saha}, \bibinfo{person}{Koichi Ueda}, {and} \bibinfo{person}{Hakan Yazarel}.}
  \bibinfo{year}{2013}\natexlab{}.
\newblock \showarticletitle{Compositional equivalence checking for models and
  code of control systems}. In \bibinfo{booktitle}{\emph{52nd IEEE Conference
  on Decision and Control}}. IEEE, \bibinfo{publisher}{IEEE},
  \bibinfo{address}{Firenze, Italy}, \bibinfo{pages}{1564--1571}.
\newblock


\bibitem[Matinnejad et~al\mbox{.}(2015)]%
        {matinnejad2015search}
\bibfield{author}{\bibinfo{person}{Reza Matinnejad}, \bibinfo{person}{Shiva
  Nejati}, \bibinfo{person}{Lionel Briand}, \bibinfo{person}{Thomas Bruckmann},
  {and} \bibinfo{person}{Claude Poull}.} \bibinfo{year}{2015}\natexlab{}.
\newblock \showarticletitle{Search-based automated testing of continuous
  controllers: Framework, tool support, and case studies}.
\newblock \bibinfo{journal}{\emph{Information and Software Technology}}
  \bibinfo{volume}{57} (\bibinfo{year}{2015}), \bibinfo{pages}{705--722}.
\newblock


\bibitem[McHugh(2012)]%
        {mchugh2012interrater}
\bibfield{author}{\bibinfo{person}{Mary~L McHugh}.}
  \bibinfo{year}{2012}\natexlab{}.
\newblock \showarticletitle{Interrater reliability: the kappa statistic}.
\newblock \bibinfo{journal}{\emph{Biochemia medica}} \bibinfo{volume}{22},
  \bibinfo{number}{3} (\bibinfo{year}{2012}), \bibinfo{pages}{276--282}.
\newblock


\bibitem[Mekdad et~al\mbox{.}(2023)]%
        {MEKDAD2023109626}
\bibfield{author}{\bibinfo{person}{Yassine Mekdad}, \bibinfo{person}{Ahmet
  Aris}, \bibinfo{person}{Leonardo Babun}, \bibinfo{person}{Abdeslam~El
  Fergougui}, \bibinfo{person}{Mauro Conti}, \bibinfo{person}{Riccardo
  Lazzeretti}, {and} \bibinfo{person}{A.~Selcuk Uluagac}.}
  \bibinfo{year}{2023}\natexlab{}.
\newblock \showarticletitle{A survey on security and privacy issues of UAVs}.
\newblock \bibinfo{journal}{\emph{Computer Networks}}  \bibinfo{volume}{224}
  (\bibinfo{year}{2023}), \bibinfo{pages}{109626}.
\newblock
\showISSN{1389-1286}
\href{https://doi.org/10.1016/j.comnet.2023.109626}{doi:\nolinkurl{10.1016/j.comnet.2023.109626}}


\bibitem[Mohamed et~al\mbox{.}(2023)]%
        {mohamed2023employing}
\bibfield{author}{\bibinfo{person}{Nachaat Mohamed},
  \bibinfo{person}{Abdussalam~Ali Ahmed}, \bibinfo{person}{Abdulgader
  Alsharif}, {and} \bibinfo{person}{Hala~J ElKhozondar}.}
  \bibinfo{year}{2023}\natexlab{}.
\newblock \showarticletitle{Employing AI-Driven Drones and Advanced Cyber
  Penetration Tools for Breakthrough Criminal Network Surveillance}. In
  \bibinfo{booktitle}{\emph{2023 IEEE 9th International Women in Engineering
  (WIE) Conference on Electrical and Computer Engineering (WIECON-ECE)}}. IEEE,
  \bibinfo{publisher}{IEEE}, \bibinfo{address}{Thiruvananthapuram, India},
  \bibinfo{pages}{1--6}.
\newblock


\bibitem[Morariu et~al\mbox{.}(2018)]%
        {MLP_morariu2018weka}
\bibfield{author}{\bibinfo{person}{Daniel Morariu}, \bibinfo{person}{Radu
  Crețulescu}, {and} \bibinfo{person}{Macarie Breazu}.}
  \bibinfo{year}{2018}\natexlab{}.
\newblock \showarticletitle{The weka multilayer perceptron classifier}.
\newblock \bibinfo{journal}{\emph{International Journal of Advanced Statistics
  and IT\&C for Economics and Life Sciences}} \bibinfo{volume}{7},
  \bibinfo{number}{1} (\bibinfo{year}{2018}).
\newblock


\bibitem[Newsome and Song(2005)]%
        {newsome2005dynamic}
\bibfield{author}{\bibinfo{person}{James Newsome} {and}
  \bibinfo{person}{Dawn~Xiaodong Song}.} \bibinfo{year}{2005}\natexlab{}.
\newblock \showarticletitle{Dynamic Taint Analysis for Automatic Detection,
  Analysis, and SignatureGeneration of Exploits on Commodity Software.}. In
  \bibinfo{booktitle}{\emph{Proceedings of the Network and Distributed System
  Security Symposium, NDSS 2005}}, Vol.~\bibinfo{volume}{5}.
  \bibinfo{publisher}{The Internet Society}, \bibinfo{address}{San Diego,
  California}, \bibinfo{pages}{3--4}.
\newblock
\urldef\tempurl%
\url{https://www.ndss-symposium.org/ndss2005/dynamic-taint-analysis-automatic-detection-analysis-and-signaturegeneration-exploits-commodity/}
\showURL{%
\tempurl}


\bibitem[PaparazziUAV(2024)]%
        {PaparazziUAV}
\bibfield{author}{\bibinfo{person}{PaparazziUAV}.}
  \bibinfo{year}{2024}\natexlab{}.
\newblock \bibinfo{title}{PaparazziUAV}.
\newblock \bibinfo{howpublished}{\url{https: //wiki.paparazziuav.org/wiki/Main
  Page}}.
\newblock
\newblock
\shownote{Accessed: 2024-04-30}.


\bibitem[Parikh(2016)]%
        {parikh2016effectiveness}
\bibfield{author}{\bibinfo{person}{Nikhilkumar~D Parikh}.}
  \bibinfo{year}{2016}\natexlab{}.
\newblock \showarticletitle{Effectiveness of teaching through mind mapping
  technique}.
\newblock \bibinfo{journal}{\emph{The International Journal of Indian
  Psychology}} \bibinfo{volume}{3}, \bibinfo{number}{3} (\bibinfo{year}{2016}),
  \bibinfo{pages}{148--156}.
\newblock


\bibitem[Payne(2014)]%
        {GitHubCompare}
\bibfield{author}{\bibinfo{person}{Brian Payne}.}
  \bibinfo{year}{2014}\natexlab{}.
\newblock \bibinfo{title}{GitHub compare}.
\newblock
  \bibinfo{howpublished}{\url{https://bayne.github.io/github-compare/\#!/compare/ArduPilot/ardupilot/paparazzi/paparazzi}}.
\newblock
\newblock
\shownote{Accessed: 2024-05-03}.


\bibitem[Pereira and Thomas(2020)]%
        {pereira2020challenges}
\bibfield{author}{\bibinfo{person}{Ana Pereira} {and} \bibinfo{person}{Carsten
  Thomas}.} \bibinfo{year}{2020}\natexlab{}.
\newblock \showarticletitle{Challenges of machine learning applied to
  safety-critical cyber-physical systems}.
\newblock \bibinfo{journal}{\emph{Machine Learning and Knowledge Extraction}}
  \bibinfo{volume}{2}, \bibinfo{number}{4} (\bibinfo{year}{2020}),
  \bibinfo{pages}{579--602}.
\newblock


\bibitem[Pixhawk(2024)]%
        {Pixhawk}
\bibfield{author}{\bibinfo{person}{Pixhawk}.} \bibinfo{year}{2024}\natexlab{}.
\newblock \bibinfo{title}{Pixhawk {{Flight Controller Hardware Project}}}.
\newblock \bibinfo{howpublished}{\url{https://pixhawk.org/standards}}.
\newblock
\newblock
\shownote{Accessed: 2024-04-30}.


\bibitem[Platt(1999)]%
        {SVM_Platt1999FastTO}
\bibfield{author}{\bibinfo{person}{John~C. Platt}.}
  \bibinfo{year}{1999}\natexlab{}.
\newblock \showarticletitle{Fast training of support vector machines using
  sequential minimal optimization, advances in kernel methods}. In
  \bibinfo{booktitle}{\emph{Fast training of support vector machines using
  sequential minimal optimization, advances in kernel methods}},
  Vol.~\bibinfo{volume}{1}. \bibinfo{publisher}{IEEE},
  \bibinfo{address}{Xiamen, China}, \bibinfo{pages}{997--1001}.
\newblock


\bibitem[Porter et~al\mbox{.}(2008)]%
        {porter2008towards}
\bibfield{author}{\bibinfo{person}{Joseph Porter}, \bibinfo{person}{G{\'a}bor
  Karsai}, \bibinfo{person}{P{\'e}ter V{\"o}lgyesi}, \bibinfo{person}{Harmon
  Nine}, \bibinfo{person}{Peter Humke}, \bibinfo{person}{Graham Hemingway},
  \bibinfo{person}{Ryan Thibodeaux}, {and} \bibinfo{person}{J{\'a}nos
  Sztipanovits}.} \bibinfo{year}{2008}\natexlab{}.
\newblock \showarticletitle{Towards model-based integration of tools and
  techniques for embedded control system design, verification, and
  implementation}. In \bibinfo{booktitle}{\emph{International Conference on
  Model Driven Engineering Languages and Systems}}. Springer,
  \bibinfo{publisher}{Springer}, \bibinfo{address}{Toulouse, France},
  \bibinfo{pages}{20--34}.
\newblock


\bibitem[PX4(2024)]%
        {PX4}
\bibfield{author}{\bibinfo{person}{PX4}.} \bibinfo{year}{2024}\natexlab{}.
\newblock \bibinfo{title}{PX4 Open Source Autopilot}.
\newblock \bibinfo{howpublished}{\url{https://px4.io/}}.
\newblock
\newblock
\shownote{Accessed: 2024-04-30}.


\bibitem[Rahman and Devanbu(2013)]%
        {rahman2013and}
\bibfield{author}{\bibinfo{person}{Foyzur Rahman} {and}
  \bibinfo{person}{Premkumar Devanbu}.} \bibinfo{year}{2013}\natexlab{}.
\newblock \showarticletitle{How, and why, process metrics are better}. In
  \bibinfo{booktitle}{\emph{2013 35th International Conference on Software
  Engineering (ICSE)}}. IEEE, \bibinfo{publisher}{IEEE}, \bibinfo{address}{San
  Francisco, CA, USA}, \bibinfo{pages}{432--441}.
\newblock


\bibitem[Reddit(2020)]%
        {Reddit}
\bibfield{author}{\bibinfo{person}{Reddit}.} \bibinfo{year}{2020}\natexlab{}.
\newblock \bibinfo{title}{Why enum type derives from uint8\_t}.
\newblock
  \bibinfo{howpublished}{\url{https://www.reddit.com/r/cpp_questions/comments/f6cdop/why_enum_type_derives_from_uint8_t/}}.
\newblock
\newblock
\shownote{Accessed: 2023-09-22}.


\bibitem[Rierson(2017)]%
        {rierson2017developing}
\bibfield{author}{\bibinfo{person}{Leanna Rierson}.}
  \bibinfo{year}{2017}\natexlab{}.
\newblock \bibinfo{booktitle}{\emph{Developing safety-critical software: a
  practical guide for aviation software and DO-178C compliance}}.
\newblock \bibinfo{publisher}{CRC Press}, \bibinfo{address}{Boca Raton,
  Florida, USA}.
\newblock


\bibitem[Turhan et~al\mbox{.}(2011)]%
        {turhan2011empirical}
\bibfield{author}{\bibinfo{person}{Burak Turhan}, \bibinfo{person}{Ayse Tosun},
  {and} \bibinfo{person}{Ayse Bener}.} \bibinfo{year}{2011}\natexlab{}.
\newblock \showarticletitle{Empirical evaluation of mixed-project defect
  prediction models}. In \bibinfo{booktitle}{\emph{2011 37th EUROMICRO
  Conference on Software Engineering and Advanced Applications}}. IEEE,
  \bibinfo{publisher}{IEEE}, \bibinfo{address}{San Francisco, California, USA},
  \bibinfo{pages}{396--403}.
\newblock


\bibitem[Van~Harmelen et~al\mbox{.}(2008)]%
        {BayesNet_van2008handbook}
\bibfield{author}{\bibinfo{person}{Frank Van~Harmelen},
  \bibinfo{person}{Vladimir Lifschitz}, {and} \bibinfo{person}{Bruce Porter}.}
  \bibinfo{year}{2008}\natexlab{}.
\newblock \bibinfo{booktitle}{\emph{Handbook of knowledge representation}}.
\newblock \bibinfo{publisher}{Elsevier}, \bibinfo{address}{Amsterdam, The
  Netherlands}.
\newblock


\bibitem[Varshney and Alemzadeh(2017)]%
        {varshney2017safety}
\bibfield{author}{\bibinfo{person}{Kush~R Varshney} {and} \bibinfo{person}{Homa
  Alemzadeh}.} \bibinfo{year}{2017}\natexlab{}.
\newblock \showarticletitle{On the safety of machine learning: Cyber-physical
  systems, decision sciences, and data products}.
\newblock \bibinfo{journal}{\emph{Big data}} \bibinfo{volume}{5},
  \bibinfo{number}{3} (\bibinfo{year}{2017}), \bibinfo{pages}{246--255}.
\newblock


\bibitem[Wickramasinghe et~al\mbox{.}(2007)]%
        {wickramasinghe2011effectiveness}
\bibfield{author}{\bibinfo{person}{Amila Wickramasinghe},
  \bibinfo{person}{Nimali Widanapathirana}, \bibinfo{person}{Osuka Kuruppu},
  \bibinfo{person}{Isurujith Liyanage}, {and} \bibinfo{person}{IMK
  Karunathilake}.} \bibinfo{year}{2007}\natexlab{}.
\newblock \showarticletitle{Effectiveness of mind maps as a learning tool for
  medical students}.
\newblock \bibinfo{journal}{\emph{South East Asian Journal of Medical
  Education}} \bibinfo{volume}{1}, \bibinfo{number}{1} (\bibinfo{year}{2007}),
  \bibinfo{pages}{30--32}.
\newblock


\bibitem[Wu et~al\mbox{.}(2019)]%
        {wu2019hyperparameter}
\bibfield{author}{\bibinfo{person}{Jia Wu}, \bibinfo{person}{Xiu-Yun Chen},
  \bibinfo{person}{Hao Zhang}, \bibinfo{person}{Li-Dong Xiong},
  \bibinfo{person}{Hang Lei}, {and} \bibinfo{person}{Si-Hao Deng}.}
  \bibinfo{year}{2019}\natexlab{}.
\newblock \showarticletitle{Hyperparameter optimization for machine learning
  models based on Bayesian optimization}.
\newblock \bibinfo{journal}{\emph{Journal of Electronic Science and
  Technology}} \bibinfo{volume}{17}, \bibinfo{number}{1}
  (\bibinfo{year}{2019}), \bibinfo{pages}{26--40}.
\newblock


\bibitem[Yaacoub et~al\mbox{.}(2020)]%
        {YAACOUB2020100218}
\bibfield{author}{\bibinfo{person}{Jean-Paul Yaacoub}, \bibinfo{person}{Hassan
  Noura}, \bibinfo{person}{Ola Salman}, {and} \bibinfo{person}{Ali Chehab}.}
  \bibinfo{year}{2020}\natexlab{}.
\newblock \showarticletitle{Security analysis of drones systems: Attacks,
  limitations, and recommendations}.
\newblock \bibinfo{journal}{\emph{Internet of Things}}  \bibinfo{volume}{11}
  (\bibinfo{year}{2020}), \bibinfo{pages}{100218}.
\newblock
\showISSN{2542-6605}
\href{https://doi.org/10.1016/j.iot.2020.100218}{doi:\nolinkurl{10.1016/j.iot.2020.100218}}


\bibitem[Zhang et~al\mbox{.}(2014)]%
        {zhang2014towards}
\bibfield{author}{\bibinfo{person}{Feng Zhang}, \bibinfo{person}{Audris
  Mockus}, \bibinfo{person}{Iman Keivanloo}, {and} \bibinfo{person}{Ying Zou}.}
  \bibinfo{year}{2014}\natexlab{}.
\newblock \showarticletitle{Towards building a universal defect prediction
  model}. In \bibinfo{booktitle}{\emph{Proceedings of the 11th Working
  Conference on Mining Software Repositories}}. \bibinfo{publisher}{Association
  for Computing Machinery,}, \bibinfo{address}{Hyderabad, India},
  \bibinfo{pages}{182--191}.
\newblock


\bibitem[Zimmer et~al\mbox{.}(2015)]%
        {zimmer2015ramifications}
\bibfield{author}{\bibinfo{person}{Michael Zimmer}, \bibinfo{person}{J~Karl
  Hedrick}, {and} \bibinfo{person}{Edward~A Lee}.}
  \bibinfo{year}{2015}\natexlab{}.
\newblock \showarticletitle{Ramifications of software implementation and
  deployment: A case study on yaw moment controller design}. In
  \bibinfo{booktitle}{\emph{2015 American Control Conference (ACC)}}. IEEE,
  \bibinfo{publisher}{IEEE}, \bibinfo{address}{Chicago, Illinois, USA},
  \bibinfo{pages}{2014--2019}.
\newblock


\bibitem[Zimmermann et~al\mbox{.}(2009)]%
        {zimmermann2009cross}
\bibfield{author}{\bibinfo{person}{Thomas Zimmermann},
  \bibinfo{person}{Nachiappan Nagappan}, \bibinfo{person}{Harald Gall},
  \bibinfo{person}{Emanuel Giger}, {and} \bibinfo{person}{Brendan Murphy}.}
  \bibinfo{year}{2009}\natexlab{}.
\newblock \showarticletitle{Cross-project defect prediction: a large scale
  experiment on data vs. domain vs. process}. In
  \bibinfo{booktitle}{\emph{Proceedings of the 7th joint meeting of the
  European software engineering conference and the ACM SIGSOFT symposium on The
  foundations of software engineering}}. \bibinfo{publisher}{Association for
  Computing Machinery}, \bibinfo{address}{New York, NY, United States},
  \bibinfo{pages}{91--100}.
\newblock


\end{thebibliography}

\end{document}